\documentclass[]{pasj02} 
\usepackage[switch,mathlines]{lineno} 
\usepackage{url}
\usepackage{graphicx}
\usepackage{diagbox} 
\usepackage{multirow}
\usepackage{placeins}
\usepackage{rotating}
\usepackage{lscape}
\usepackage{longtable} 
\usepackage{tabularx}
\usepackage{booktabs}
\usepackage{xcolor}
\usepackage{soul}
\sethlcolor{yellow}
\soulregister\citet7
\soulregister\citep7
\newcommand{\Rnum}[1]{\uppercase\expandafter{\romannumeral #1 \relax}}
\newcommand{\rnum}[1]{\lowercase\expandafter{\romannumeral #1 \relax}}

\jyear{2026}
\Received{2026/05/03}
\Accepted{}

\begin{document} 

\title{Variability analysis of K giants for their use as mid-infrared standard stars}

\author{
 Yuki \textsc{Kojima},\altaffilmark{1}
 Takafumi \textsc{Kamizuka},\altaffilmark{1,}$^{*}$\orcid{0000-0001-6268-619X} \email{kamizuka@ioa.s.u-tokyo.ac.jp} 
 Takashi \textsc{Miyata},\altaffilmark{1}
 Yuki \textsc{Hirao},\altaffilmark{1}\orcid{0000-0003-4776-8618}
 Itsuki \textsc{Sakon},\altaffilmark{1}\orcid{0000-0001-7641-5497}
 Akira C. \textsc{Naruse},\altaffilmark{1}
 Riko \textsc{Senoo}\altaffilmark{1}\orcid{0009-0009-5776-163X}
}
\altaffiltext{1}{Institute of Astronomy, Graduate School of Science, The University of Tokyo, 2-21-1 Osawa, Mitaka, Tokyo 181-0015, Japan}



\maketitle

\begin{abstract}
In ground-based observations, we need to calibrate data using standard stars close to the observation target for atmospheric absorption correction. To observe objects distributed across the entire sky, we need to increase the number of standard stars in the mid-infrared (MIR) region.
K-type giant stars (K giants) are promising candidates for MIR standard stars because they are numerous and bright in the MIR. To study their utility as MIR standard stars, we examined the photometric stability of K giants in the MIR using Gaia DR3 and NEOWISE data in the $W1$ ($3.4 \> \mathrm{\mu m}$) and $W2$ ($4.6 \> \mathrm{\mu m}$) bands. We extracted 320 K giants with high-precision photometric data and calculated the standard deviation and peak-to-valley value for their time-series data. 
Using them, 291 stars (90.9\%) were judged to be non-variable at the level of $0.01 \> \mathrm{mag}$ and stable enough for MIR standard stars. This result suggests that a large fraction of K giants are useful as MIR standard stars. Moreover, all stars classified as likely variables in the MIR are either listed in existing optical variable star catalogs or show detectable variability in optical data. We also find that more luminous K giants tend to be variable. By combining known variability information with this luminosity trend, we can select MIR standard stars from a large sample of K giants with a probability of 97.2\%.
In the end, we discuss how to observe a target and a K giant simultaneously and the sky area over which such observations are possible.
\end{abstract} 

This is a pre-copyedited, author-produced version of an article accepted for publication in ``Publications of the Astronomical Society of Japan'' following peer review. The version of record is available online at [https://doi.org/10.1093/pasj/psag160].

\section{Introduction}
\label{sec:intro}
In ground-based astronomical observations, observational data are inevitably affected by atmospheric absorption. In order to achieve accurate photometry, this effect must be corrected through calibration. For this purpose, an object whose brightness is stable and known is observed together with a science target, and the ratio of the measured fluxes is used to determine the target flux (relative photometry). 
Such an object is called a standard star. Since atmospheric absorption varies with time, it is desirable to observe a target and a standard star with minimal time difference, preferably simultaneously, to ensure reliable photometry. This is particularly critical in the mid-infrared (MIR) region, where the atmospheric absorption is more severe. 

Most of the standard stars conventionally used in MIR observations were defined by Cohen et al. in a series of papers (Cohen et al. \yearcite{cohen1992a}, \yearcite{cohen1992b}, \yearcite{cohen1995}, \yearcite{cohen1996a}, \yearcite{cohen1996b}, \yearcite{cohen1999}). In total, 436 stars were presented as MIR standard stars in the entire sky, which means that there is only one MIR standard star per 95\,$\mathrm{deg}^2$ on average. It is highly unlikely that a target and a standard star can be observed in the same field of view (FoV). A larger number of MIR standard stars are required to enable accurate MIR observations over wide areas of the sky.  

K-type giant stars (hereafter K giants) are promising candidates for MIR standard stars because they are intrinsically bright in the MIR, numerous, and widely distributed across the sky. Indeed, 70\% of the MIR standard star candidates selected by \citet{cohen1999} as normal, non-variable, and MIR-bright (25-$\mu$m flux density$>$1\,Jy) stars were K giants (401/573 objects).

If K giants are found to be usable as MIR standard stars, accurate MIR observations (i.e., accurate correction for the atmospheric transmittance) would become possible over a larger area of the sky. For use as standard stars, temporal stability is the most basic requirement. If a high fraction of K giants meet this requirement, we can use K giants at least as reference stars for detecting relative photometric or spectroscopic variations, although the use of K giants for absolute calibration is still limited by the difficulties in predicting the depths of molecular absorption bands \citep{sloan2015}. In this paper, we focus on the temporal stability of K giants to examine their suitability as MIR standard stars.
\par 
Some previous studies have investigated the photometric variability of K giants and revealed that most do not exhibit large variations on timescales of days to months at optical wavelengths. For example, \citet{percy1993} monitored 49 of 231 K giants classified as named or suspected variables in the Yale Catalog of Bright Stars \citep{hoffleit1982} over three months in the $B$ and $V$ bands, and only two were identified as variables. \citet{henry2000} observed 84 K giants for periods of up to several months, and only four stars showed a standard deviation exceeding $0.01 \> \mathrm{mag}$ in the optical. 
However, these studies primarily addressed short-term variability. Long-term monitoring is also required to study such variations in detail. Moreover, the previous studies have been limited to optical wavelengths, leaving the stability of K giants in the MIR largely uncertain. 
Therefore, the long-term MIR variability of K giants should be investigated to assess their suitability as MIR standard stars.
\par 
For investigating year-to-year variability of K giants in the MIR, data from the Near-Earth Object Wide-field Infrared Survey Explorer (NEOWISE; Mainzer et al. \yearcite{mainzer2011}, \yearcite{mainzer2014}) reactivation mission are particularly valuable. NEOWISE had repeatedly observed the entire sky from 2013 to 2024 in two MIR bands, $W1$ ($3.4 \> \mathrm{\mu m}$) and $W2$ ($4.6 \> \mathrm{\mu m}$). In this study, we analyze the NEOWISE data in detail to assess the MIR variability of K giants and to evaluate whether K giants can serve as reliable MIR standard stars.
\par 
This paper is organized as follows. Section \ref{sec:selection} describes the sample analyzed in this study. Section \ref{sec:methods} outlines the methods used to examine the MIR variability of the sample, and section \ref{sec:results} presents the results of the analysis. In section \ref{sec:discussion}, we discuss variability trends as a function of stellar properties and evaluate the area where actual MIR observations are possible when using K giants as MIR standard stars.

\section{Sample Selection}
\label{sec:selection}
Here we describe K-giant samples used in this study and MIR observation data for them.

\subsection{Gaia DR3}
\label{sec:gaiadr3}
Our K-giant samples were selected from Gaia DR3 (\cite{gaia2016}; \cite{gaia2023}). Gaia DR3 provides stellar parameters such as chemical composition, effective temperature, color, mass, and radial velocity for more than 470 million objects, which are available in the Gaia DR3 \texttt{gaia\_source} table\footnote{\url{https://gaia.aip.de/metadata/gaiadr3/gaia_source/}} and \texttt{astrophysical\_parameters} table\footnote{\url{https://gaia.aip.de/metadata/gaiadr3/astrophysical_parameters/}} in the Gaia ESA Archive\footnote{\url{https://gea.esac.esa.int/archive/}}. Using these tables, we extracted stars with effective temperatures $T_{\mathrm{eff}}$ between $3700$ and $5200\> \mathrm{K}$ and stellar radii larger than $10 \, R_\odot$ as K-giant samples. As a result, 5895835 stars were selected.

\subsection{NEOWISE}
\label{sec:neowise}
Next, we investigated MIR variability of the K-giant samples using NEOWISE data. In order to evaluate the stability as accurately as possible, the photometric measurements must be of high precision.
The uncertainty of NEOWISE measurements is minimized around $8 \> \mathrm{mag}$ in both the $W1$ and $W2$ bands (see figures 6 and 7 in section \Rnum{2}.1.c.\rnum{3}. of the Explanatory Supplement to the NEOWISE Data Release Products\footnote{\url{https://wise2.ipac.caltech.edu/docs/release/neowise/expsup/sec2_1c.html}}). We therefore limited our samples to stars with $W1$ and $W2$ magnitudes between $8.0$ and $8.5 \> \mathrm{mag}$. 
For this purpose, we first identified the correspondence between Gaia DR3 sources and AllWISE sources using the Gaia DR3 \texttt{allwise\_best\_neighbor} table\footnote{\url{https://gaia.aip.de/metadata/gaiaedr3/allwise_best_neighbour/}}.
Based on these matches, we acquired the $W1$ and $W2$ magnitudes from the AllWISE catalog \citep{cutri2021}. 
We extracted 139610 K-giant samples with $W1$ and $W2$ magnitudes between 8.0 and $8.5 \> \mathrm{mag}$. We excluded cases in which two or more AllWISE sources were assigned to one Gaia source in \texttt{allwise\_best\_neighbor}.

Time variations in the $W1$ and $W2$ bands were examined using data from the NEOWISE Final Data Release\footnote{\url{https://wise2.ipac.caltech.edu/docs/release/neowise/neowise_final_release_intro.html}}. We cross-matched the selected K giants with the NEOWISE Single-exposure Source Database\footnote{\url{https://wise2.ipac.caltech.edu/docs/release/neowise/expsup/sec2_1.html}} and extracted their time-series data using \texttt{astroquery.ipac.irsa} module \citep{ginsburg2019}, with a cross-matching radius of 5 arcsec.
To ensure accurate detection of variability, we retained only high-quality measurements, subject to the following criteria: signal-to-noise ratio ($S/N$) greater than 10.0; frame quality not flagged as the lowest quality; not affected by South Atlantic Anomaly, moon light, or known artifacts; the best image quality; not associated with a known solar system object; good point-spread-function (PSF) profile fitting; successful background sky fitting; and fewer than 5\% saturated pixels. The applied criteria are summarized in table \ref{tab:first}.

\begin{table}[tbp]
  \tbl{Summary of selection criteria on NEOWISE data.}{%
  \begin{tabular}{cccc}
      \hline
      Criteria & Meaning \\ 
      \hline
      ph\_qual = A & signal-to-noise ratio larger than 10.0 \\
      qual\_frame > 0.0 & not the lowest frame quality  \\
      saa\_sep > 5.0 & not affected by South Atlantic Anomaly \\
      moon\_masked = 0 & not affected by moon light \\
      sso\_flg = 0 & not associated with a known solar system object \\
      cc\_flags = 0 & not affected by known artifacts \\
      qi\_fact = 1.0 & the best image quality \\
      w1/2\_rchi2 < 50 & good PSF profile fitting  \\
      w1/2\_sat < 0.05 & saturated pixels less than 5\% \\
      w1/w2\_sky $\neq \mathrm{NAN}$ & successful background sky fitting \\
      \hline
    \end{tabular}}\label{tab:first}
\end{table}

\subsection{Further Classification}
\label{sec:further_classification}
Previous studies suggested that variability amplitudes depend on spectral types, with late K giants exhibiting larger amplitudes than early K giants (e.g., \cite{jorissen1997}; \cite{fekel1998}; \cite{henry2000}; \cite{ciardi2011}).
To examine such spectral-type dependence, we classified our K-giant samples into three classes based on $T_{\mathrm{eff}}$: late-class $ (3700 \> < \> T_{\mathrm{eff}} \> \le \> 4200 \> \mathrm{K})$, middle-class $ (4200 \> < \> T_{\mathrm{eff}} \> \le \> 4700 \> \mathrm{K})$, and early-class $ (4700 \> < \> T_{\mathrm{eff}} \> \le \> 5200 \> \mathrm{K})$. The classification yielded 41249 late-class, 52160 middle-class, and 46201 early-class stars.
\par 
Gaia DR3 provides a variability flag for each object. We classified objects in our sample for which Gaia detected visible variability as G-Var objects, and those for which no variability was found as G-NA objects. Among the whole 139610 K giants, 25248 stars were classified as G-Var objects, and 114362 stars as G-NA objects. The number of stars in G-Var and G-NA for each spectral class is summarized in table \ref{tab:second}. 

\begin{table}[tbp]
  \tbl{Summary of classification.}{%
  \begin{tabular}{crrr}
  \hline
  \multicolumn{1}{c}{} & G-Var & G-NA & Total \\
  \hline late & 19694 & 21555 & 41249 \\ 
  middle & 3995 & 48165 & 52160 \\
  early & 1559 & 44642 & 46201 \\
  \hline
  Total & 25248 & 114362 & 139610 \\
\hline
\end{tabular}}\label{tab:second}
\end{table}

\section{Methods}
\label{sec:methods}
We examined the time variation of the $W1$- and $W2$-band brightnesses of the selected stars. To investigate long-term variability, it is necessary to consider the stability of the instrument. Seasonal variations in the photometric zero point have been reported throughout the NEOWISE survey (see figure 3 in section \Rnum{4}.2.d.\rnum{2} of the Explanatory Supplement to the NEOWISE Data Release Products\footnote{\url{https://wise2.ipac.caltech.edu/docs/release/neowise/expsup/sec4_2d.html#monitor_zero}}).
In particular, the $W2$ band exhibits variations of $\sim0.03 \>  \mathrm{mag}$ over the survey and up to $\sim0.06 \>  \mathrm{mag}$ in the final month. The systematic error caused by this variation is not corrected in the archived data and must be removed when examining the variability at the 0.01-mag level. The zero-point variation data provided in section \Rnum{4}.2.d.\rnum{2} of the Explanatory Supplement to the NEOWISE Data Release Products\footnote{\url{https://wise2.ipac.caltech.edu/docs/release/neowise/expsup/sec4_2d.html#monitor_zero}} were therefore used to correct the time-series photometry, allowing an accurate investigation of MIR variability. Since the zero-point variation data do not cover dates earlier than $\mathrm{MJD} = 56784.2856287300$, we restricted our analysis to the time range for which zero-point corrections are possible, thereby avoiding mixing corrected and uncorrected data. Although the uncertainty of this zero-point variation needs to be considered, no definite value is known. We consider this uncertainty in detail in section \ref{sec:results} later. 
\par 
From the magnitudes $m$ and their errors $\Delta m$, we derived the fluxes $f$ and the flux errors $\Delta f$ as follows:
\begin{equation}\label{eq:magtoflux}
    f = f_0 \times 10^{-0.4m},
\end{equation}
\begin{equation}\label{eq:magtoflerr}
    \Delta f = f_0 \times 10^{-0.4m} \times (10^{0.4\Delta m}-1).
\end{equation}
$f_0$ is the zero-point flux density and its value is as follows:\footnote{\url{https://irsa.ipac.caltech.edu/data/WISE/docs/release/All-Sky/expsup/sec4_4h.html}}
\begin{equation}
  f_0 = 
  \left\{ 
\begin{array}{ll}
309.540 \, \mathrm{Jy} & (W1) \\
171.787 \, \mathrm{Jy} & (W2).
\end{array} \right.
\end{equation}
Using $f$ and $\Delta f$, we conducted the analysis based on flux. 
\par 
NEOWISE observed most of the samples in two periods per year while orbiting the Earth. Multiple observations were conducted during each semiannual period, which is referred to as an epoch. To remove outliers such as cosmic-ray hits, we applied $3\sigma$ clipping for the data within each epoch and then computed an averaged flux (hereafter epoch-averaged flux). In addition, we calculated the signal-to-noise ratio ($S/N$) for each epoch-averaged flux using standard error propagation.
Considering that $n$ data with fluxes $f_i \, (i=1,2,...,n)$ and their errors $\Delta f_i \, (i=1,2,...,n)$ are in each epoch, the signal ($S$) was defined as the epoch-averaged flux, and the noise ($N$) as the square root of the sum of squares of the flux errors divided by the number of data points in the epoch, then we obtained $S/N$ for each epoch as follows:
\begin{equation}\label{eq:signal}
    S = \frac{1}{n}\sum^n_{i=1} f_i,
\end{equation}
\begin{equation}\label{eq:noise}
    N = \frac{1}{n}\sqrt{\sum^n_{i=1}\Delta f_i^2},
\end{equation}
\begin{equation}\label{eq:s_to_n}
    S/N = \frac{\frac{1}{n}\sum^n_{i=1} f_i }{\frac{1}{n}\sqrt{\sum^n_{i=1}\Delta f_i^2}} = \frac{\sum^n_{i=1} f_i}{\sqrt{\sum^n_{i=1}\Delta f_i^2}}.
\end{equation}

Although the NEOWISE mission spanned 10.6 years and scanned the sky 21 times, not all of the sample stars have reliable data across all epochs. Furthermore, as noted above, data prior to $\mathrm{MJD} = 56784.2856287300$ were excluded. Consequently, for the MIR variability analysis, we restricted the sample to K giants with at least 19 epochs available in both $W1$ and $W2$.

We also set a criterion for the $S/N$ of each epoch-averaged flux to detect 1\% variability at the 99.7\% confidence level as follows.
We assumed that measured flux of a non-variable star fluctuates following a normal distribution with variance $\sigma_\mathrm{limit}^2$, where $\sigma_\mathrm{limit}$ represents a standard deviation due to the measurement error. If $n$ samples are drawn from the distribution, the ratio of the sample standard deviation ($\sigma_\mathrm{sample}$) to $\sigma_\mathrm{limit}$ follows:
\begin{equation}
\displaystyle
\sigma_\mathrm{sample}/\sigma_\mathrm{limit}=\sqrt{\frac{\chi^2(n-1)}{n-1}} ,
\end{equation}
where $\chi^2(n-1)$ denotes a chi-squared distribution with $(n-1)$ degrees of freedom. For $n=19$, the upper bound of the 99.7\% confidence interval is $\sigma_\mathrm{sample}/\sigma_\mathrm{limit} = 1.469$. By extracting objects that have $\sigma_\mathrm{sample}$ smaller than $1.469 \, \sigma_\mathrm{limit}$, we can select non-variable stars at the 99.7\% confidence level.

When we observe a variable star, the expected value of $\sigma_\mathrm{sample}^2$ of the star can be expressed as: 
\begin{equation}
\label{eq:sigma_sample}
\displaystyle  \sigma_\mathrm{sample}^2 = \sigma_\mathrm{intr}^2 + \sigma_\mathrm{limit}^2,
\end{equation} 
where $\sigma_\mathrm{intr}$ represents the standard deviation due to the intrinsic variability of the star. 
When $\sigma_\mathrm{sample}$ for such a star is at the threshold for the variability detection, i.e., $\sigma_\mathrm{sample}/\sigma_\mathrm{limit} = 1.469$, equation \eqref{eq:sigma_sample} is expressed as follows:
\begin{equation}
\displaystyle  (1.469\sigma_\mathrm{limit})^2 = \sigma_\mathrm{intr}^2 + \sigma_\mathrm{limit}^2.
\end{equation} 
This yields $\sigma_\mathrm{intr} = \sqrt{1.469^2-1^2} \, \sigma_\mathrm{limit} \sim  \sigma_\mathrm{limit}$.
This means that the variability with $\sigma_\mathrm{intr} \sim  \sigma_\mathrm{limit}$ can be detected. In this study, we set $\sigma_\mathrm{limit} < 0.0033 \> \mathrm{mag}$ which allows us to detect $0.01 \> \mathrm{mag}$ variability. To achieve this $\sigma_\mathrm{limit}$, we adopted only epoch-averaged data with $S/N \> > \>300$. 

\par
Applying the criteria on $S/N$ of the epoch-averaged data and the number of epochs, 320 K giants were selected. Among them, 6 are late-class (1 G-Var, 5 G-NA), 123 are middle-class (2 G-Var, 121 G-NA), and 191 are early-class (4 G-Var, 187 G-NA) K giants. The classification of these 320 K giants is summarized in table \ref{tab:320Kg_bd}.

\begin{table}[tbp]
  \tbl{Breakdown of the 320 K giants with high-quality NEOWISE data.\footnotemark[$*$]}{%
  \begin{tabular}{crrr}
  \hline
  \multicolumn{1}{c}{} & G-Var & G-NA & Total \\
  \hline late & 1 (0) & 5 (2) & 6 (2) \\ 
  middle & 2 (0) & 121 (101) & 123 (101) \\
  early & 4 (0) & 187 (148) & 191 (148) \\
  \hline
  Total & 7 (0) & 313 (291) & 320 (291) \\
  \hline 
\end{tabular}}\label{tab:320Kg_bd}
\begin{tabnote}
{\footnotesize
\footnotemark[$*$] Values in parentheses represent the numbers of non-variable stars classified in this work. 
}
\end{tabnote}
\end{table}

\par
As indicators of MIR variability, we calculated three quantities in each band for each object: a standard deviation of epoch-averaged fluxes ($\sigma_\mathrm{obs}$), a peak-to-valley value of epoch-averaged fluxes ($\mathrm{PV}$) and a typical value of observational uncertainty due to the measurement error of NEOWISE ($\sigma_\mathrm{limit}$). $\sigma_\mathrm{limit}$ was calculated as the mean value of $N$ for all epochs. 

We classified stars that satisfy the following two criteria in both $W1$ and $W2$ as non-variable in the MIR, i.e., suitable for use as MIR standard stars:
\begin{equation}\label{eq:var_judge1}
    \displaystyle  \sigma_\mathrm{obs} / \sigma_\mathrm{limit} < 1.469,
\end{equation}
\begin{equation}\label{eq:var_judge2}
    \displaystyle  \mathrm{PV} / \sigma_\mathrm{limit} < 7.30.
\end{equation}
The threshold of $7.30$ was determined as follows.
If variability were defined as any epoch exceeding $\pm n\sigma_\mathrm{limit}$ and the acceptable false-positive rate was $0.5\%$, we require that the probability of all 19-epoch data lying within $\pm n\sigma_\mathrm{limit}$ is $p^{19} = 1 - 0.005 = 0.995$, where $p$ is a probability that a single sample lies within $\pm n \sigma_\mathrm{limit}$. Solving for $p$ gives $p=(1 - 0.005)^{1/19} = 0.9997$, corresponding to $n=3.65$. Hence, the threshold was set to 7.30. 
\par 
The K giants that do not meet the above criteria were identified as variables, and we divided the variable K giants into two groups: `likely variable’ and `possible variable’. We calculated the correlation coefficient between the $W1$ and $W2$ fluxes ($r$) for each star. A star was classified as a likely variable if (1) $\sigma_\mathrm{obs}$ exceeded $2 \, \sigma_\mathrm{limit}$ in both $W1$ and $W2$, 
and (2) $r$ was greater than 0.5,
otherwise, it was classified as a possible variable. 

\section{Results}
\label{sec:results}
\subsection{Evaluation of zero-point uncertainty}
\label{sec:siglimcorrection}
\begin{figure}[tbp]
\begin{center}
\includegraphics[width=80mm]{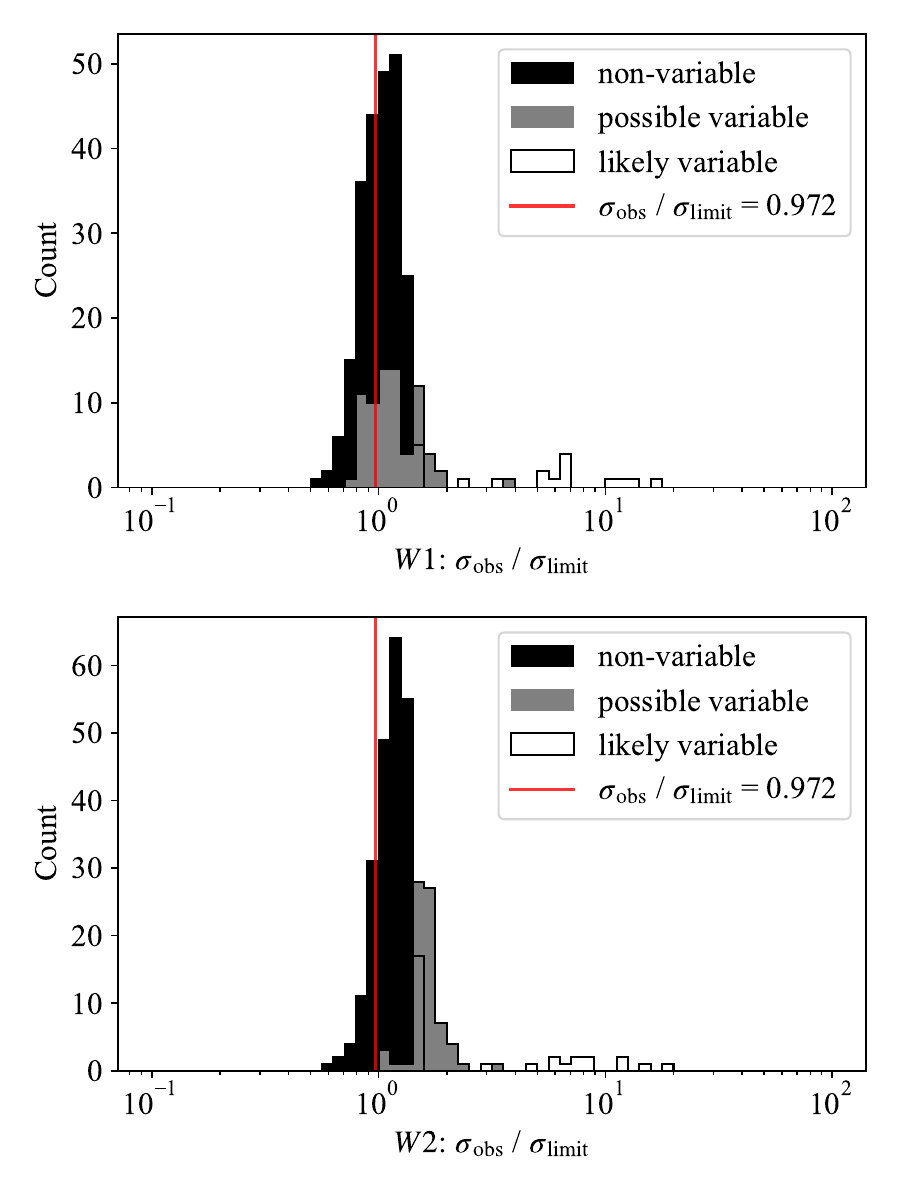}
\end{center}
\caption{Distribution of the $\sigma_\mathrm{obs}/\sigma_\mathrm{limit}$ for the 320 samples in the $W1$ and $W2$ bands without considering zero-point uncertainty. The black, gray, and white parts represent non-variable stars, possible variable stars, and likely variable stars, respectively. The red lines are drawn at $\sigma_\mathrm{obs} / \sigma_{\mathrm{limit}} = 0.972$, which are the peak positions expected from the ideal distribution of $\sigma_\mathrm{obs}/\sigma_\mathrm{limit}$ for non-variable samples, $\sqrt{\chi^2(19-1)/(19-1)}$. {Alt text: Two histograms. The top panel shows the distribution of the ratio of a standard deviation of epoch-averaged fluxes to a typical value of observational uncertainty due to the measurement error of NEOWISE in $W1$ for the 320 samples across logarithmically spaced bins. The x axis is on a logarithmic scale, ranging from 0.1 to 100, with bins evenly spaced in logarithmic space. The y axis represents the number of stars per bin. Three stellar populations are included: non-variable, possible variable, and likely variable. The bottom panel shows the same distribution in $W2$.} }\label{fig:sigobssiglim_peak}
\end{figure}

Figure \ref{fig:sigobssiglim_peak} shows the distributions of $\sigma_\mathrm{obs}/\sigma_\mathrm{limit}$ 
in the $W1$ and $W2$ for the 320 samples without considering zero-point uncertainty (see also section \ref{sec:methods}). The red vertical lines indicate the peak positions expected from the probability density function of $\sqrt{\chi^2(19-1)/(19-1)}$, which represents the ideal distribution of $\sigma_\mathrm{obs}/\sigma_\mathrm{limit}$ for non-variable samples. Comparing the actual peak positions with the expected ones, the former is slightly larger than or comparable to the latter in $W1$, while in $W2$ the former is clearly larger than the latter. This shift in the peak position suggests that $\sigma_\mathrm{limit}$ is underestimated, because increasing $\sigma_\mathrm{limit}$ would shift the histogram of $\sigma_\mathrm{obs}/\sigma_\mathrm{limit}$ toward smaller values, bringing the peak closer to the expected position. 
\par
\begin{figure}[tbp]
\begin{center}
\includegraphics[width=80mm]{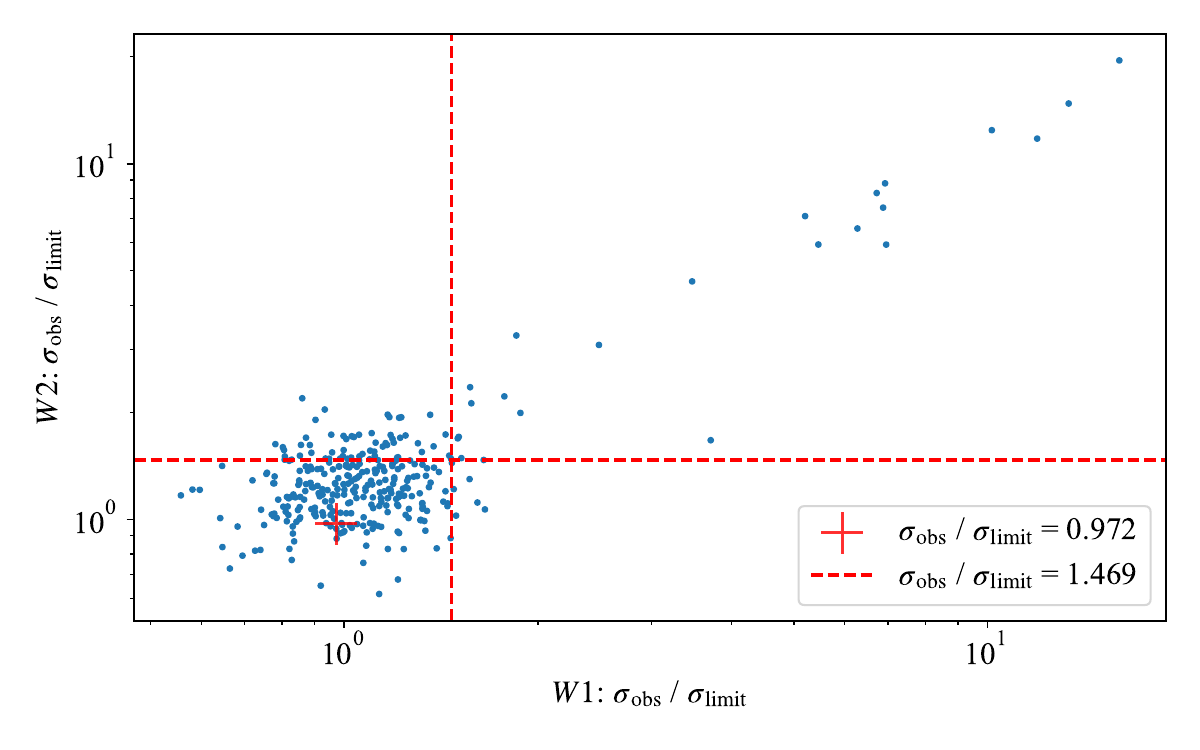}
\end{center}
\caption{Scatter plot of the $\sigma_\mathrm{obs} / \sigma_{\mathrm{limit}}$ for the 320
samples in the $W1$ and $W2$ bands without considering zero-point uncertainty. The red cross represents where the $\sigma_\mathrm{obs} / \sigma_{\mathrm{limit}}$ is equal to $0.972$ in both $W1$ and $W2$. The red dashed lines represent where the $\sigma_\mathrm{obs} / \sigma_{\mathrm{limit}}$ is equal to $1.469$ in each axis.
{Alt text: A scatter plot. Both of the x axis and the y axis show the ratio of a standard deviation of epoch-averaged fluxes to a typical value of observational uncertainty due to the measurement error of NEOWISE, which are plotted on a logarithmic scale and range from about 0.5 to about 20. The x axis corresponds to $W1$ and the y axis corresponds to $W2$.}}\label{fig:sigobssiglim}
\end{figure}

Figure \ref{fig:sigobssiglim} shows a scatter plot of $\sigma_\mathrm{obs}/\sigma_\mathrm{limit}$ in $W1$ and $W2$. The red dashed lines indicate the threshold for variability detection at $\sigma_\mathrm{obs}/\sigma_\mathrm{limit}=1.469$. The line in $W1$ appears to properly separate stars that deviate from the non-variable population, whereas the line in $W2$ passes through the region where samples are densely concentrated and seems to impose an overly stringent condition; it separates not only prominent variable stars but also a substantial fraction of the non-variable stars from the main population. This behavior also suggests a possible underestimation of $\sigma_\mathrm{limit}$. If $\sigma_\mathrm{limit}$ gets larger, the entire sample in figure \ref{fig:sigobssiglim} would shift toward the lower-left direction, and the threshold at $\sigma_\mathrm{obs}/\sigma_\mathrm{limit}=1.469$ in $W2$ would separate stars that are separated from the main population as in $W1$.

\par
A possible cause of this underestimation is that the zero-point uncertainty has not been considered. 
According to section \Rnum{4}.2.d.\rnum{2} of the Explanatory Supplement to the NEOWISE Data Release Products\footnote{\url{https://wise2.ipac.caltech.edu/docs/release/neowise/expsup/sec4_2d.html}}, the standard deviation of the residuals between a temperature-dependent model of the zero-point variation and the actual variation 
is approximately $0.002 \> \mathrm{mag}$ in both $W1$ and $W2$. The Supplement concludes that the resulting photometric uncertainty due to these residuals is at most 0.2\%. Assuming that the model adequately reproduces the temperature dependence of the zero-point variations, the brightness uncertainty due to the residuals not removed by the model can be regarded as the uncertainty in the zero-point variation. We therefore re-evaluate $\sigma_\mathrm{limit}$ assuming that this uncertainty is at its maximum value of 0.002 mag and replace it as follows:
\begin{equation}\label{eq:sigmalimit_replace}
\sigma_\mathrm{limit} \mapsto \sqrt{\sigma_\mathrm{limit}^2 + \left(f_\mathrm{mean} \times 0.002 \times 0.4 \log 10\right)^2},
\end{equation}
where $f_\mathrm{mean}$ is the mean value of the epoch-averaged fluxes for all epochs.

\par
\begin{figure}[tbp]
\begin{center}
\includegraphics[width=80mm]{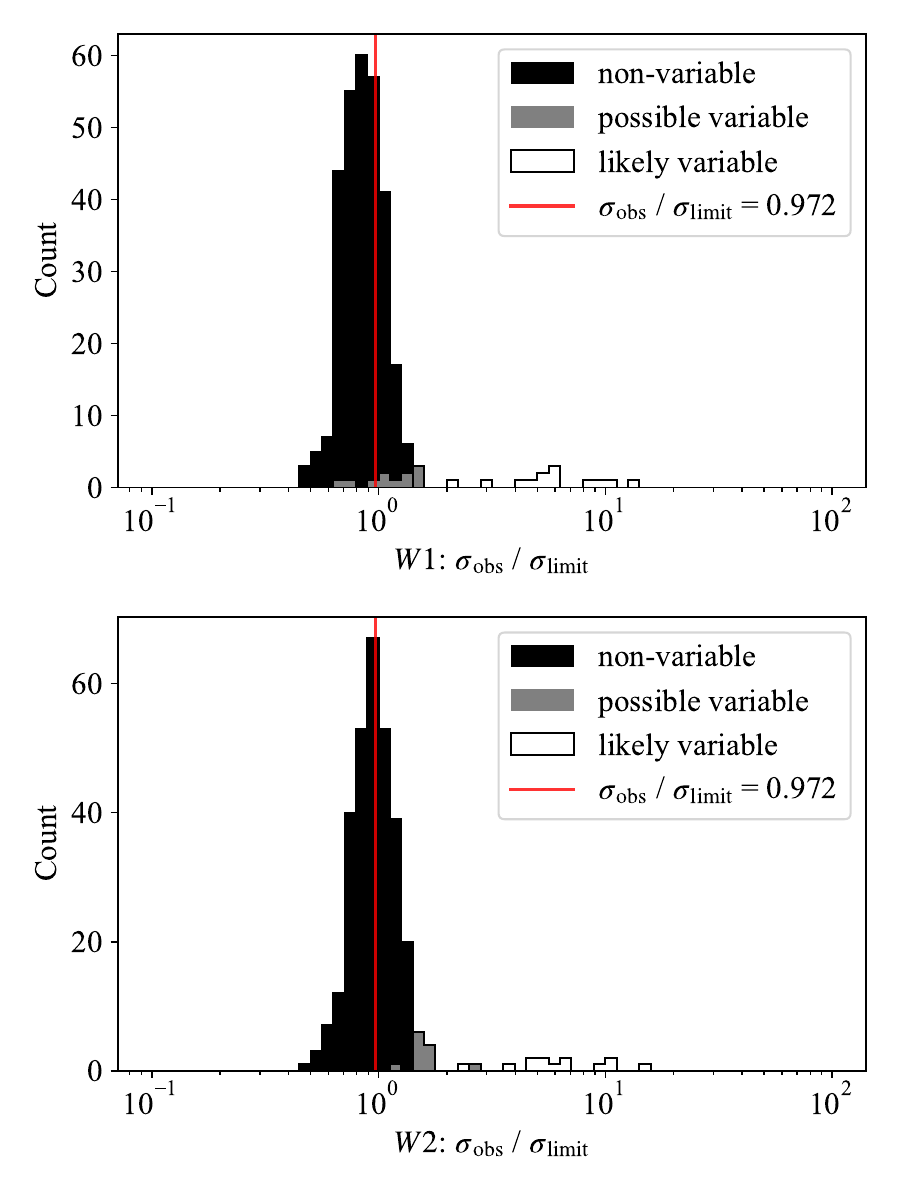}
\end{center}
\caption{Same as figure \ref{fig:sigobssiglim_peak}, but $\sigma_\mathrm{limit}$ is re-evaluated assuming that the uncertainty in the zero-point variation is $0.002 \> \mathrm{mag}$ in both $W1$ and $W2$.
{Alt text: Two histograms. The top panel shows the distribution of the ratio of a standard deviation of epoch-averaged fluxes to a typical value of observational uncertainty due to the measurement error of NEOWISE in $W1$ for the 320 samples across logarithmically spaced bins. The x axis is on a logarithmic scale, ranging from 0.1 to 100, with bins evenly spaced in logarithmic space. The y axis represents the number of stars per bin. Three stellar populations are included: non-variable, possible variable, and likely variable. The bottom panel shows the same distribution in $W2$.}
}\label{fig:sigobssiglim_corrected_peak}
\end{figure}
\begin{figure}[tbp]
\begin{center}
\includegraphics[width=80mm]{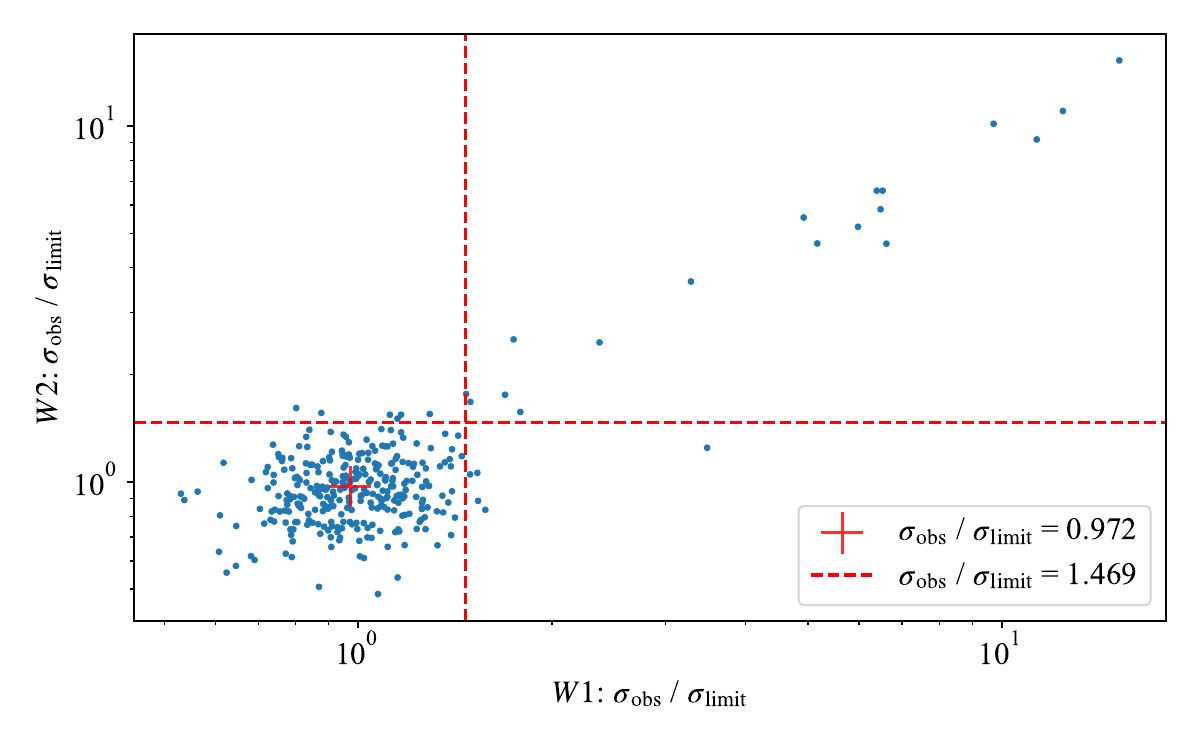}
\end{center}
\caption{Same as figure \ref{fig:sigobssiglim}, but $\sigma_\mathrm{limit}$ is re-evaluated assuming that the uncertainty in the zero-point variation is $0.002 \> \mathrm{mag}$ in both $W1$ and $W2$.
{Alt text: A scatter plot. Both of the x axis and the y axis show the ratio of a standard deviation of epoch-averaged fluxes to a typical value of observational uncertainty due to the measurement error of NEOWISE, which are plotted on a logarithmic scale and range from about 0.5 to about 20. The x axis corresponds to $W1$ and the y axis corresponds to $W2$.}}\label{fig:sigobssiglim_corrected}
\end{figure}

Figures \ref{fig:sigobssiglim_corrected_peak} and \ref{fig:sigobssiglim_corrected} show how the plots corresponding to figures \ref{fig:sigobssiglim_peak} and \ref{fig:sigobssiglim} change with the $\sigma_\mathrm{limit}$ re-evaluated as equation \eqref{eq:sigmalimit_replace}. From figure \ref{fig:sigobssiglim_corrected_peak}, it can be seen that the clear discrepancy between the actual and expected peak positions is resolved in the $W2$ distribution of $\sigma_\mathrm{obs}/\sigma_\mathrm{limit}$, while in $W1$ the actual peak position shifts to the left of the expected one. From figure \ref{fig:sigobssiglim_corrected}, it can be seen that the line at $\sigma_\mathrm{obs}/\sigma_\mathrm{limit}=1.469$ in $W2$ no longer passes through the region where samples are densely concentrated, as was the case before. 
The excessive shift of the actual peak position in the $W1$ in figure \ref{fig:sigobssiglim_corrected_peak} suggests that the zero-point uncertainty in $W1$ in reality is smaller than $0.002 \> \mathrm{mag}$ and adopting the upper-limit value led to an overestimation of $\sigma_\mathrm{limit}$ in $W1$.

\par
\begin{figure}[tbp]
\begin{center}
\includegraphics[width=80mm]{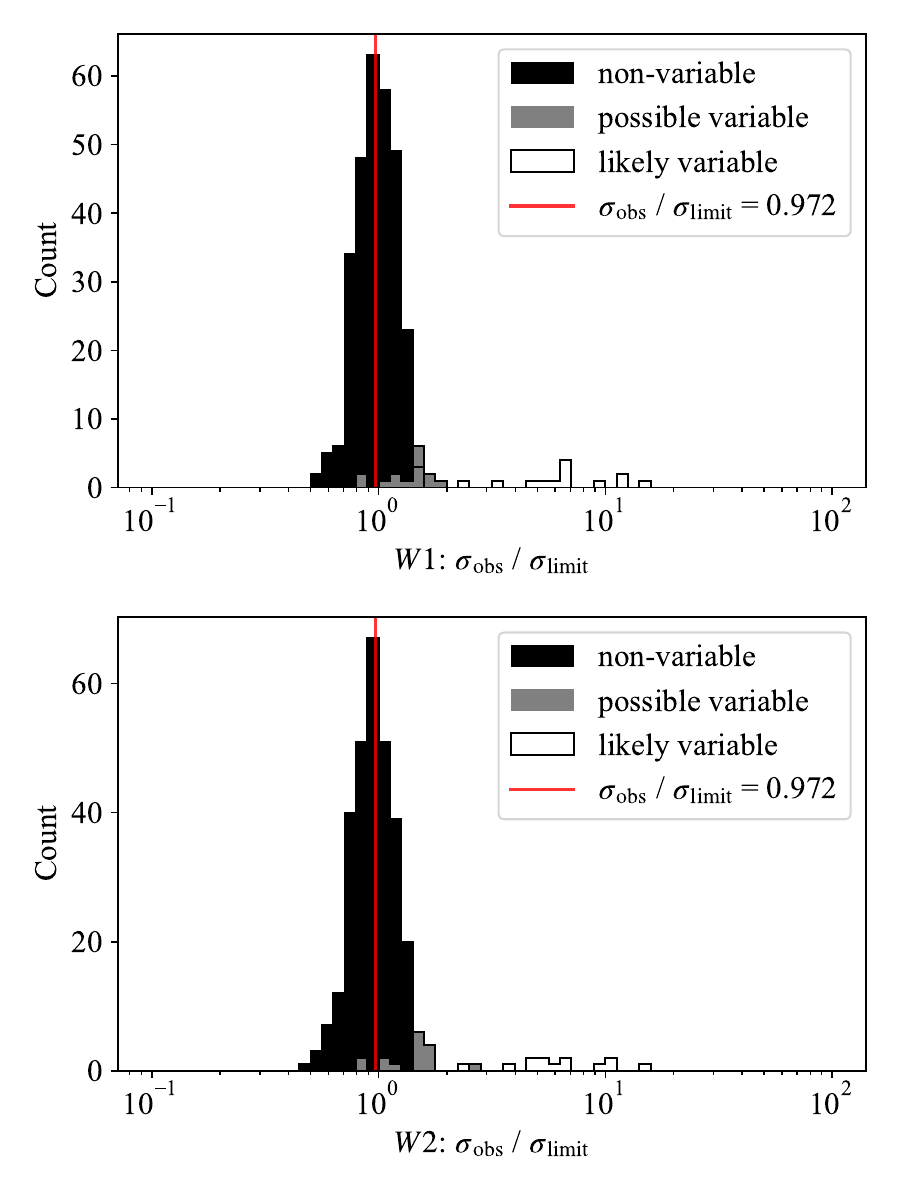}
\end{center}
\caption{Same as figure \ref{fig:sigobssiglim_peak}, but $\sigma_\mathrm{limit}$ is re-evaluated assuming that the uncertainty in the zero-point variation is $0.001 \> \mathrm{mag}$ in $W1$ and $0.002 \> \mathrm{mag}$ in $W2$.
{Alt text: Two histograms. The top panel shows the distribution of the ratio of a standard deviation of epoch-averaged fluxes to a typical value of observational uncertainty due to the measurement error of NEOWISE in $W1$ for the 320 samples across logarithmically spaced bins. The x axis is on a logarithmic scale, ranging from 0.1 to 100, with bins evenly spaced in logarithmic space. The y axis represents the number of stars per bin. Three stellar populations are included: non-variable, possible variable, likely variable. The bottom panel shows the same distribution in $W2$.}}\label{fig:sigobssiglim_corrected_2_peak}
\end{figure}
\begin{figure}[tbp]
\begin{center}
\includegraphics[width=80mm]{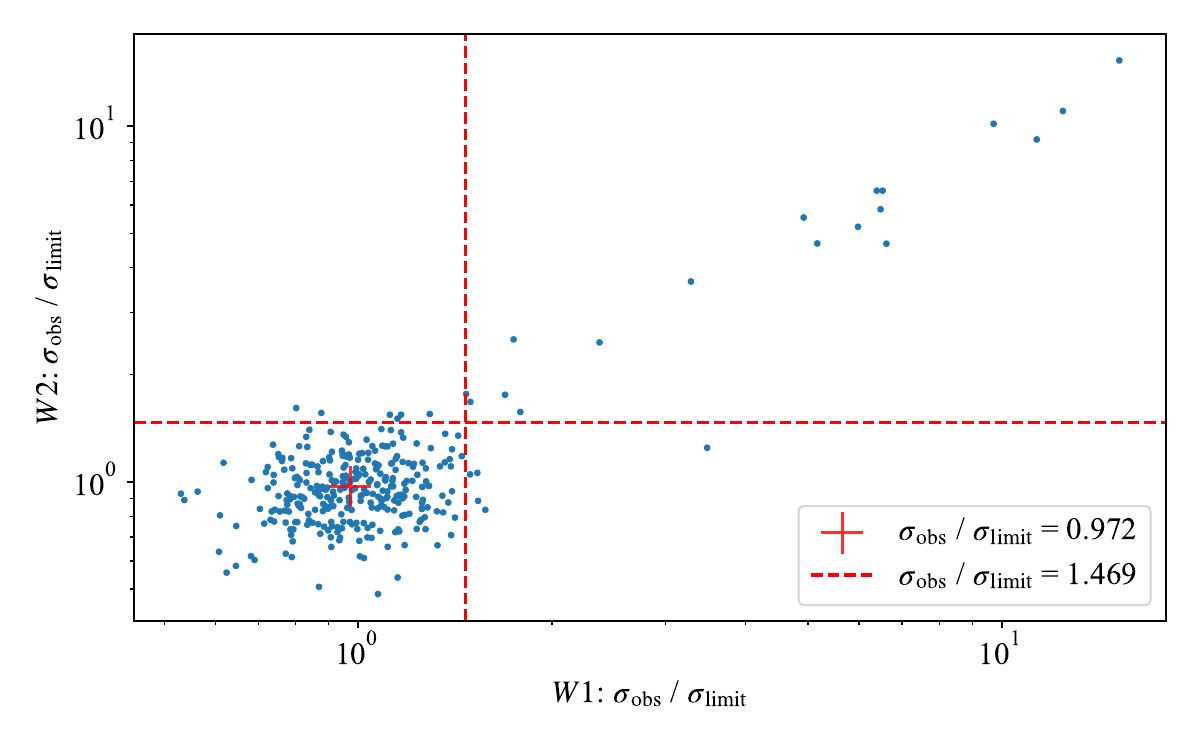}
\end{center}
\caption{Same as figure \ref{fig:sigobssiglim}, but $\sigma_\mathrm{limit}$ is re-evaluated assuming that the uncertainty in the zero-point variation is $0.001 \> \mathrm{mag}$ in the $W1$ and $0.002 \> \mathrm{mag}$ in the $W2$.
{Alt text: A scatter plot. Both of the x axis and the y axis show the ratio of a standard deviation of epoch-averaged fluxes to a typical value of observational uncertainty due to the measurement error of NEOWISE, which are plotted on a logarithmic scale and range from about 0.5 to about 20. The x axis corresponds to $W1$ and the y axis corresponds to $W2$.}
}\label{fig:sigobssiglim_corrected_2}
\end{figure}

Then we reassessed $\sigma_\mathrm{limit}$ in the $W1$ by assuming a zero-point variation uncertainty of $0.001 \> \mathrm{mag}$ instead of $0.002 \> \mathrm{mag}$, in order to examine whether the overestimation of $\sigma_\mathrm{limit}$ in the $W1$ can be reduced. Specifically, the original values of $\sigma_\mathrm{limit}$ in $W1$ were replaced as follows:
\begin{equation}\label{eq:sigmalimit_replace_0.1}
\sigma_\mathrm{limit} \mapsto \sqrt{\sigma_\mathrm{limit}^2 + \left(f_\mathrm{mean} \times 0.001 \times 0.4 \log 10\right)^2}.
\end{equation}
With this replacement of $\sigma_\mathrm{limit}$, the plots corresponding to figures \ref{fig:sigobssiglim_corrected_peak} and \ref{fig:sigobssiglim_corrected} became those shown in figures \ref{fig:sigobssiglim_corrected_2_peak} and \ref{fig:sigobssiglim_corrected_2}. These figures show that, for both $W1$ and $W2$, the actual peak positions agree well with the expected ones. This indicates that the uncertainty in the zero-point variation can be appropriately accounted for by assuming values of $0.001 \> \mathrm{mag}$ for $W1$ and $0.002 \> \mathrm{mag}$ for $W2$. In the following analysis, we used these redefined values of $\sigma_\mathrm{limit}$ for the variability classification.

\subsection{Variability judge}
We performed variability judge for the 320 K-giant samples using the re-evaluated $\sigma_\mathrm{limit}$, and the result was that 291 samples (90.9\%) were classified as non-variable, 13 as likely variable, and 16 as possible variable. This result suggests that more than 90\% of K giants have the potential to be used as MIR standard stars. 
\par
\begin{figure*}[tbp]
\begin{center}
\includegraphics[width=160mm]{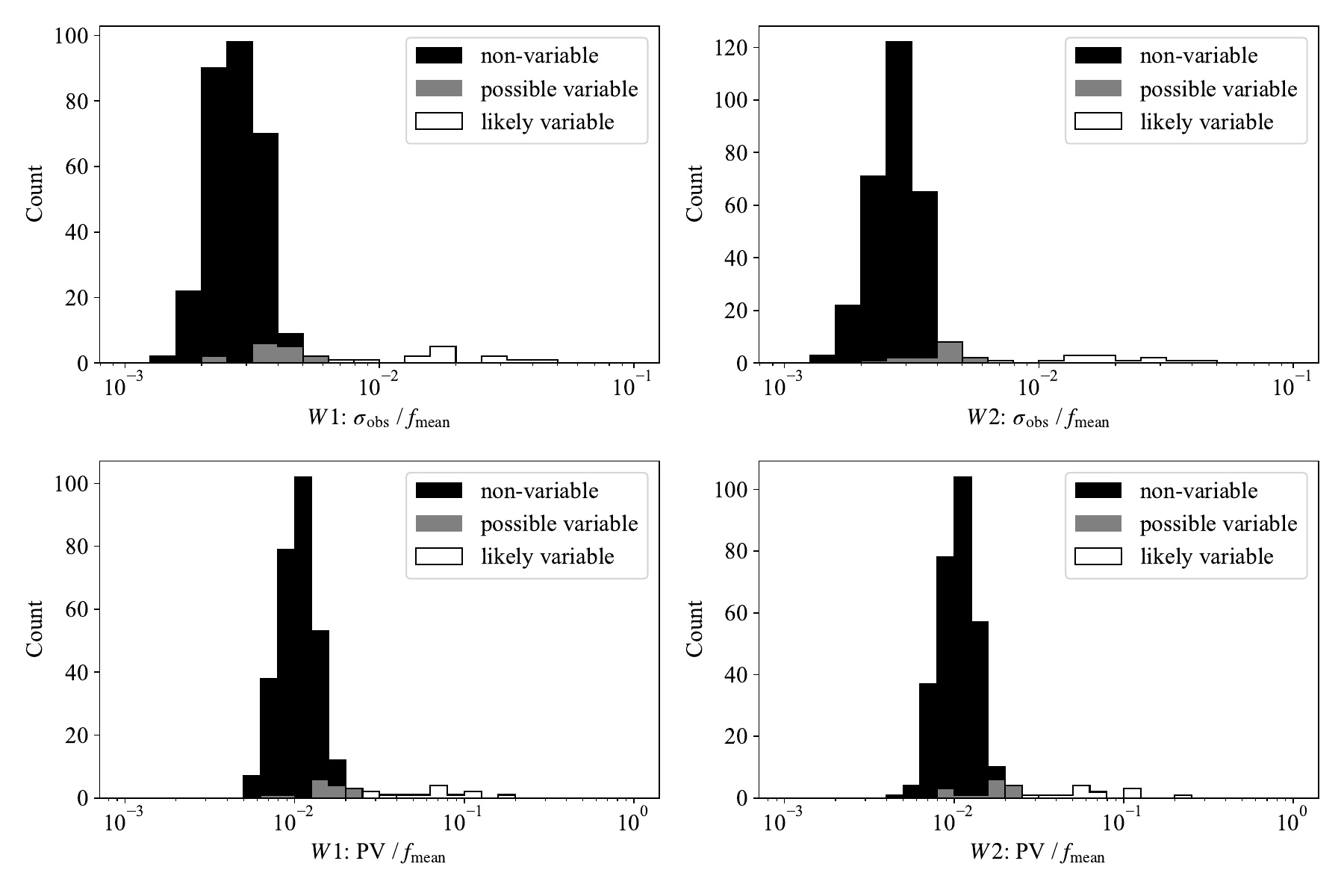}
\end{center}
\caption{Distributions of the $\sigma_\mathrm{obs}/f_\mathrm{mean}$ (top) and $\mathrm{PV}/f_\mathrm{mean}$ (bottom) for the 320 samples in the $W1$ and $W2$ bands. $\sigma_\mathrm{limit}$ is re-evaluated assuming that the uncertainty in the zero-point variation is $0.001 \> \mathrm{mag}$ in $W1$ and $0.002 \> \mathrm{mag}$ in $W2$.
{Alt text: 
Four histograms. Top-left and top-right panels show the distributions of the ratio of the standard deviation of the epoch-averaged flux to its mean value for the $W1$ and $W2$ data, respectively. The x axis is on a logarithmic scale ranging from 0.001 to 0.1, and the y axis represents the number of stars. Bottom panels are similar, but show histograms of the distributions of the ratio of the peak-to-valley value of the epoch-averaged flux to its mean. The x axis is on a logarithmic scale ranging from 0.001 to 1.
}
}\label{fig:sigobs_pv_siglim_corrected_hist}
\end{figure*}

Figure \ref{fig:sigobs_pv_siglim_corrected_hist} shows the distributions of $\sigma_\mathrm{obs}/f_\mathrm{mean}$ and $\mathrm{PV}/f_\mathrm{mean}$ for the 320 samples. Black, gray, and white histograms represent non-variable, possible variable, and likely variable stars, respectively. Focusing on the peaks of the non-variable distributions, we find that our analysis can detect variability at levels of 0.3\% in standard deviation and 1\% in PV in both $W1$ and $W2$. This indicates that K giants are highly likely to be stable at these levels and therefore usable as MIR standard stars.

\subsection{Properties of variable stars}
Table \ref{tab:29vKg} summarizes the properties such as Gaia DR3 ID, $T_\mathrm{eff}$ and $\sigma_\mathrm{obs}$ of the 29 K giants classified as variable. The complete version of table \ref{tab:29vKg} including the 291 non-variable samples is available as supplementary data in e-table 1.\footnote{ E-table 1 is available only on the online edition as the supplementary data.} 
\par
Figures \ref{fig:vstar1} and \ref{fig:vstar2} show the light curves of the 13 likely variables and 16 possible variables in $W1$ and $W2$. The markers represent the epoch-averaged flux, $S$ calculated as equation \eqref{eq:signal}. The sizes of the error bars are determined in the same manner as the re-definition of $\sigma_\mathrm{limit}$ using $S$ and $N$ derived from equation \eqref{eq:noise} as follows: 
\begin{equation}\label{eq:errorbar}
\left\{
\begin{array}{ll}
\sqrt{N^2 + \left(S \times 0.001 \times 0.4 \log 10\right)^2} & (W1), \\ [5pt]
\sqrt{N^2 + \left(S \times 0.002 \times 0.4 \log 10\right)^2} & (W2).
\end{array}
\right.
\end{equation}
This is for appropriately evaluating the error of the epoch-averaged flux considering the uncertainty of the zero-point variation, just like in the case of $\sigma_\mathrm{limit}$. 
\par
Table \ref{tab:conditions_shifted} summarizes, for the 29 samples classified as variable, which of the equations \eqref{eq:var_judge1} and \eqref{eq:var_judge2} are not satisfied in the $W1$ and/or $W2$.
The 13 K giants that do not satisfy both criteria in both $W1$ and $W2$ correspond to the 13 likely variables. Their light curves show well-synchronized variability in $W1$ and $W2$, supporting that they are true variable stars. None of the variable stars that do not satisfy the equation \eqref{eq:var_judge2} satisfies the equation \eqref{eq:var_judge1}.  
This indicates that the K-giant samples do not include objects that exhibit sudden variability in only a single epoch.

\begin{landscape}
\begin{table}
  \caption{Properties of the 29 variable K giants.}
  \label{tab:29vKg}
  \centering
  \small
  \begin{tabular}{cccccccccccccc}
  \hline
  \multicolumn{1}{c}{\multirow{2}{*}{Gaia DR3$^*$ }} & \multicolumn{1}{c}{\multirow{2}{*}{RA$^*$ }} & \multicolumn{1}{c}{\multirow{2}{*}{Dec$^*$ }} & \multicolumn{1}{c}{\multirow{2}{*}{$T_\mathrm{eff}$ [K]$^*$ }} & \multicolumn{1}{c}{\multirow{2}{*}{$R$ [$R_\odot$]$^*$ }} & \multicolumn{4}{c}{$W1$ [Jy]} & \multicolumn{4}{c}{$W2$ [Jy]} & \multicolumn{1}{c}{\multirow{2}{*}{Vflag$^\dagger$ }} \\
   & & & & & $f_\mathrm{mean}$ & $\sigma_\mathrm{obs}$ & $\mathrm{PV}$ & $\sigma_\mathrm{limit}$&  $f_\mathrm{mean}$ & $\sigma_\mathrm{obs}$ & $\mathrm{PV}$ & $\sigma_\mathrm{limit}$& \\
  \hline 
1152862135276060416 & 08:40:17.1 & +89:11:14.8 & 3823 & 46 & 0.17 & 0.00057 & 0.0023 & 0.00049 & 0.079 & 0.00037 & 0.0015 & 0.00024 & Possible V \\
1386577316172313472 & 16:12:48.3 & +45:35:33.4 & 4344 & 25 & 0.16 & 0.00075 & 0.0030 & 0.00050 & 0.080 & 0.00026 & 0.00099 & 0.00025 & Possible V \\
1402492712624687744 & 15:45:00.3 & +49:39:32.5 & 4798 & 11 & 0.18 & 0.00063 & 0.0024 & 0.00056 & 0.093 & 0.00044 & 0.0018 & 0.00028 & Possible V \\
1434332473421360384 & 17:16:59.3 & +59:31:56.7 & 4597 & 12 & 0.19 & 0.0017 & 0.0068 & 0.00050 & 0.094 & 0.00032 & 0.0013 & 0.00026 & Possible V \\
1628812475235542912 & 16:35:15.8 & +63:23:54.7 & 4575 & 12 & 0.14 & 0.00068 & 0.0023 & 0.00039 & 0.072 & 0.00052 & 0.0020 & 0.00021 & Possible V \\
1631129318033022208 & 17:18:34.4 & +63:57:02.2 & 4765 & 17 & 0.19 & 0.00074 & 0.0028 & 0.00049 & 0.094 & 0.00027 & 0.00092 & 0.00025 & Possible V \\
1634875869545101568 & 16:46:57.1 & +64:30:24.3 & 4543 & 41 & 0.18 & 0.00070 & 0.0025 & 0.00048 & 0.087 & 0.00043 & 0.0016 & 0.00024 & Possible V \\
1656283292218148608 & 16:57:23.0 & +74:36:34.9 & 4374 & 43 & 0.15 & 0.0022 & 0.0060 & 0.00044 & 0.073 & 0.0012 & 0.0037 & 0.00021 & Likely V \\
1712726790349542656 & 13:32:46.0 & +75:24:37.5 & 4731 & 72 & 0.18 & 0.0081 & 0.030 & 0.00053 & 0.091 & 0.0041 & 0.019 & 0.00027 & Likely V \\
1714026718034997888 & 14:07:46.6 & +77:08:58.7 & 4476 & 82 & 0.15 & 0.0014 & 0.0043 & 0.00043 & 0.077 & 0.00084 & 0.0027 & 0.00023 & Likely V \\
1715132521790874496 & 13:32:47.3 & +78:37:39.7 & 4924 & 13 & 0.17 & 0.0034 & 0.013 & 0.00052 & 0.090 & 0.0013 & 0.0046 & 0.00027 & Likely V \\
1717925521843961088 & 12:09:26.8 & +79:42:10.0 & 4678 & 104 & 0.18 & 0.00094 & 0.0040 & 0.00055 & 0.10 & 0.00053 & 0.0020 & 0.00030 & Possible V \\
2261764588786332928 & 19:22:41.5 & +69:42:55.2 & 4841 & 23 & 0.15 & 0.00036 & 0.0013 & 0.00041 & 0.076 & 0.00034 & 0.0016 & 0.00022 & Possible V \\
2269004151299971712 & 18:09:26.5 & +75:13:54.9 & 4314 & 98 & 0.13 & 0.0024 & 0.0088 & 0.00037 & 0.071 & 0.0012 & 0.0043 & 0.00021 & Likely V \\
2286588258509743104 & 23:35:48.1 & +81:44:50.4 & 4727 & 44 & 0.17 & 0.0013 & 0.0052 & 0.00053 & 0.086 & 0.00064 & 0.0024 & 0.00026 & Likely V \\
2287589260767635968 & 23:11:44.9 & +82:32:58.6 & 5012 & 13 & 0.17 & 0.0031 & 0.0099 & 0.00052 & 0.090 & 0.0014 & 0.0046 & 0.00027 & Likely V \\
2305789515397475968 & 19:48:29.1 & +89:22:00.1 & 4307 & 27 & 0.18 & 0.00094 & 0.0037 & 0.00053 & 0.085 & 0.00040 & 0.0014 & 0.00025 & Possible V \\
4663944058052504448 & 05:07:59.1 & -64:19:06.0 & 4353 & 70 & 0.13 & 0.0040 & 0.014 & 0.00033 & 0.069 & 0.0021 & 0.0071 & 0.00019 & Likely V \\
4685297054896048640 & 00:19:11.3 & -75:09:16.7 & 5068 & 11 & 0.14 & 0.0041 & 0.013 & 0.00043 & 0.071 & 0.0023 & 0.0072 & 0.00023 & Likely V \\
5189520301273329664 & 08:15:22.3 & -86:57:57.7 & 3725 & 280 & 0.15 & 0.00050 & 0.0019 & 0.00043 & 0.074 & 0.00033 & 0.0013 & 0.00022 & Possible V \\
5189628470025658368 & 06:19:25.6 & -87:14:00.3 & 4599 & 37 & 0.18 & 0.00086 & 0.0037 & 0.00056 & 0.090 & 0.00024 & 0.00083 & 0.00027 & Possible V \\
5198673568073712384 & 10:12:54.9 & -81:00:40.3 & 4742 & 11 & 0.20 & 0.00093 & 0.0035 & 0.00059 & 0.10 & 0.00025 & 0.00091 & 0.00030 & Possible V \\
5260523983352322944 & 06:14:45.7 & -76:59:42.0 & 4729 & 10 & 0.18 & 0.0059 & 0.022 & 0.00052 & 0.091 & 0.0025 & 0.0095 & 0.00027 & Likely V \\
5260812776953098752 & 06:52:57.2 & -76:08:52.8 & 3781 & 91 & 0.15 & 0.0028 & 0.011 & 0.00044 & 0.075 & 0.0015 & 0.0048 & 0.00023 & Likely V \\
5264741813038579584 & 06:08:03.9 & -74:41:30.6 & 4810 & 90 & 0.19 & 0.0035 & 0.014 & 0.00053 & 0.10 & 0.0018 & 0.0067 & 0.00028 & Likely V \\
5287384777540350720 & 07:37:39.0 & -65:26:19.8 & 4741 & 42 & 0.15 & 0.00066 & 0.0025 & 0.00044 & 0.074 & 0.00038 & 0.0016 & 0.00022 & Possible V \\
5292106424068248320 & 07:17:21.7 & -61:51:34.6 & 4778 & 11 & 0.19 & 0.00071 & 0.0024 & 0.00055 & 0.093 & 0.00043 & 0.0019 & 0.00028 & Possible V \\
5482584852094345472 & 06:20:52.6 & -60:00:04.8 & 4918 & 12 & 0.15 & 0.00030 & 0.0011 & 0.00037 & 0.077 & 0.00034 & 0.0015 & 0.00021 & Possible V \\
5483308987877527168 & 06:48:03.7 & -59:13:00.9 & 4668 & 41 & 0.16 & 0.0024 & 0.0070 & 0.00046 & 0.077 & 0.0011 & 0.0033 & 0.00023 & Likely V \\
\hline
\end{tabular}
\vspace{1ex}
  \footnotesize
  \begin{flushleft}
    $^*$ Data from Gaia DR3. RA and Dec are given in the ICRS (ep=J2016.0). \\
    $^\dagger$ Likely V = likely variable, Possible V = possible variable.
  \end{flushleft}
\end{table}
\end{landscape}

\begin{table*}[tbp]
  \centering
  \caption{Summary of variability classification of the 29 variable K giants.}\label{tab:conditions_shifted}
  \renewcommand{\arraystretch}{1.2}
  \begin{tabular}{llcccc}
    \toprule
    & & \multicolumn{4}{c}{$\sigma_\mathrm{obs} / \sigma_\mathrm{limit} > 1.469$} \\
    \cmidrule(lr){3-6}
    & & $W1$ \& $W2$ & only $W1$ & only $W2$ & neither \\
    \midrule
    \multirow{4}{*}{$\mathrm{PV} / \sigma_\mathrm{limit} > 7.30$} 
    & $W1$ \& $W2$ & 13 & 0 & 0 & 0 \\
    & only $W1$ & 1 & 1 & 0 & 0 \\
    & only $W2$ & 1 & 0 & 1 & 0 \\
    & neither & 3 & 4 & 5 & 0 \\
    \bottomrule
  \end{tabular}
\end{table*}

\begin{figure*}[htbp]
\begin{center}
\includegraphics[width=0.8\linewidth]{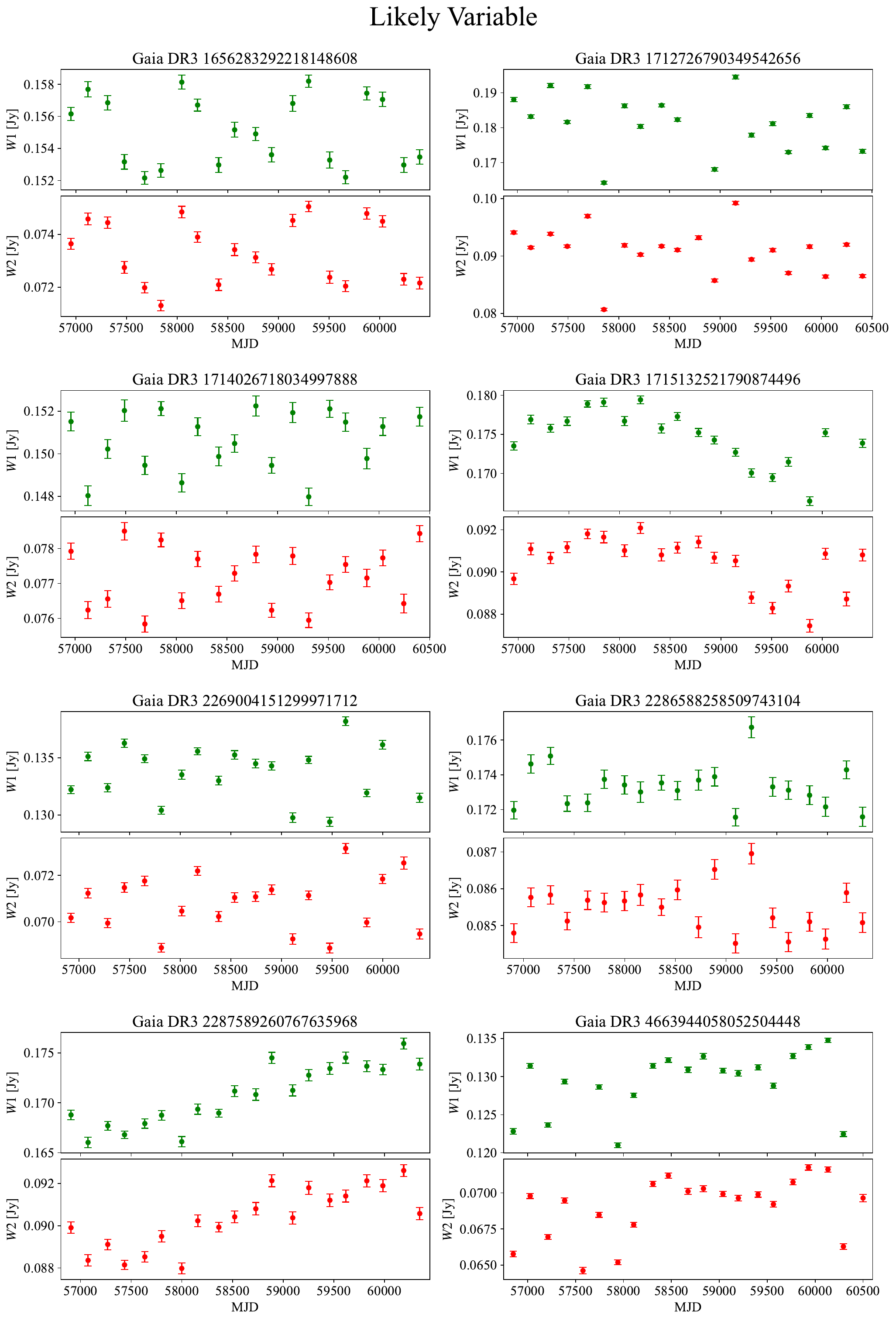}
\end{center}
\caption{Light curves of 13 K giants classified as likely variable in the $W1$ (green) and $W2$ (red). Each round shape marker represents an epoch-averaged flux and the size of each error bar is calculated from $S$ and $N$ as equation \eqref{eq:errorbar}.
{Alt text: 
Light curves for eight of the 13 likely variables are shown. For each object, vertically stacked two plots showing the $W1$ and $W2$ data are presented, and the Gaia DR3 ID is shown above them. The x axis shows Modified Julian Date from about 57000 to 60500, and the y axis shows the flux density in Jansky for the $W1$ and $W2$ bands in the upper and lower panels, respectively.
}}\label{fig:vstar1}
\end{figure*}

\begin{figure*}[htbp]
\addtocounter{figure}{-1}
\begin{center}
\includegraphics[width=0.8\linewidth]{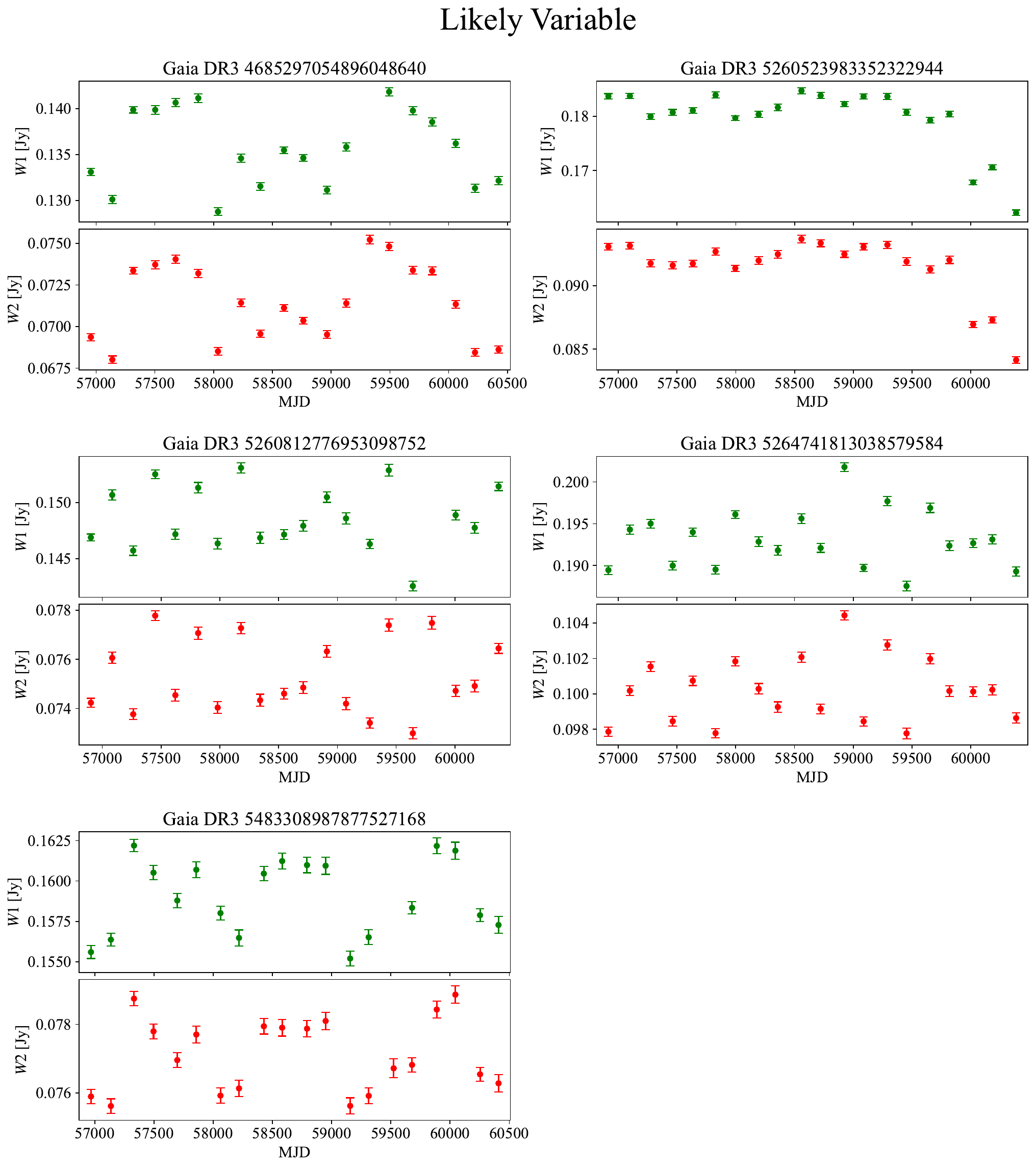}
\end{center}
\caption{(Continued)
{Alt text:
Same as the previous page, but for the remaining five likely variables.
}
}
\end{figure*}

\begin{figure*}[htbp]
\begin{center}
\includegraphics[width=0.8\linewidth]{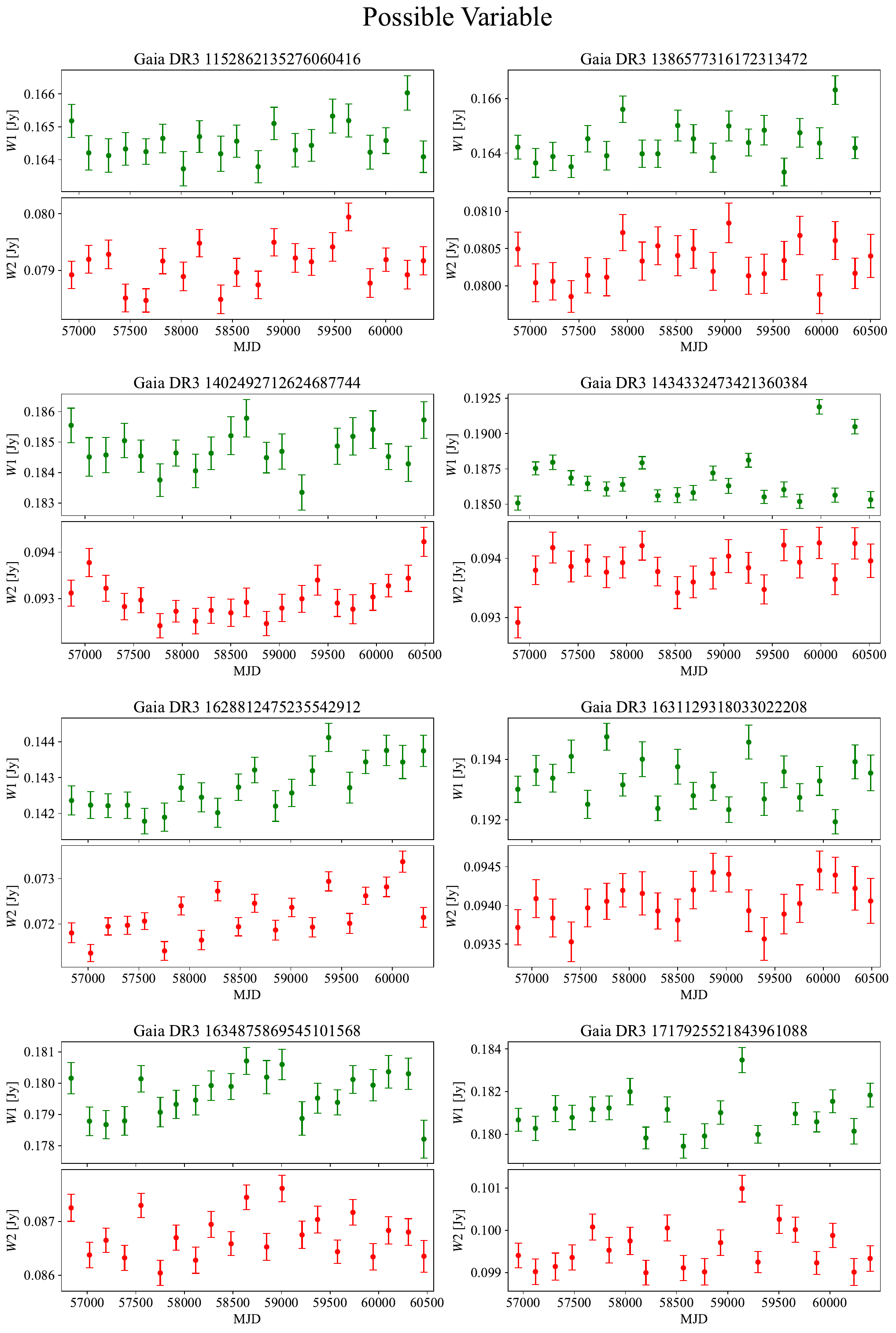}
\end{center}
\caption{Light curves of 16 K giants classified as possible variable in the $W1$ (green) and $W2$ (red). Each round shape marker represents an epoch-averaged flux and the size of each error bar is calculated from $S$ and $N$ as equation \eqref{eq:errorbar}.
{Alt text: 
Light curves for eight of the 16 possible variables are shown. For each object, vertically stacked two plots showing the $W1$ and $W2$ data are presented, and the Gaia DR3 ID is shown above them. The x axis shows Modified Julian Date from about 57000 to 60500, and the y axis shows the flux density in Jansky for the $W1$ and $W2$ bands in the upper and lower panels, respectively.
}}\label{fig:vstar2}
\end{figure*}

\begin{figure*}[htbp]
\addtocounter{figure}{-1}
\begin{center}
\includegraphics[width=0.8\linewidth]{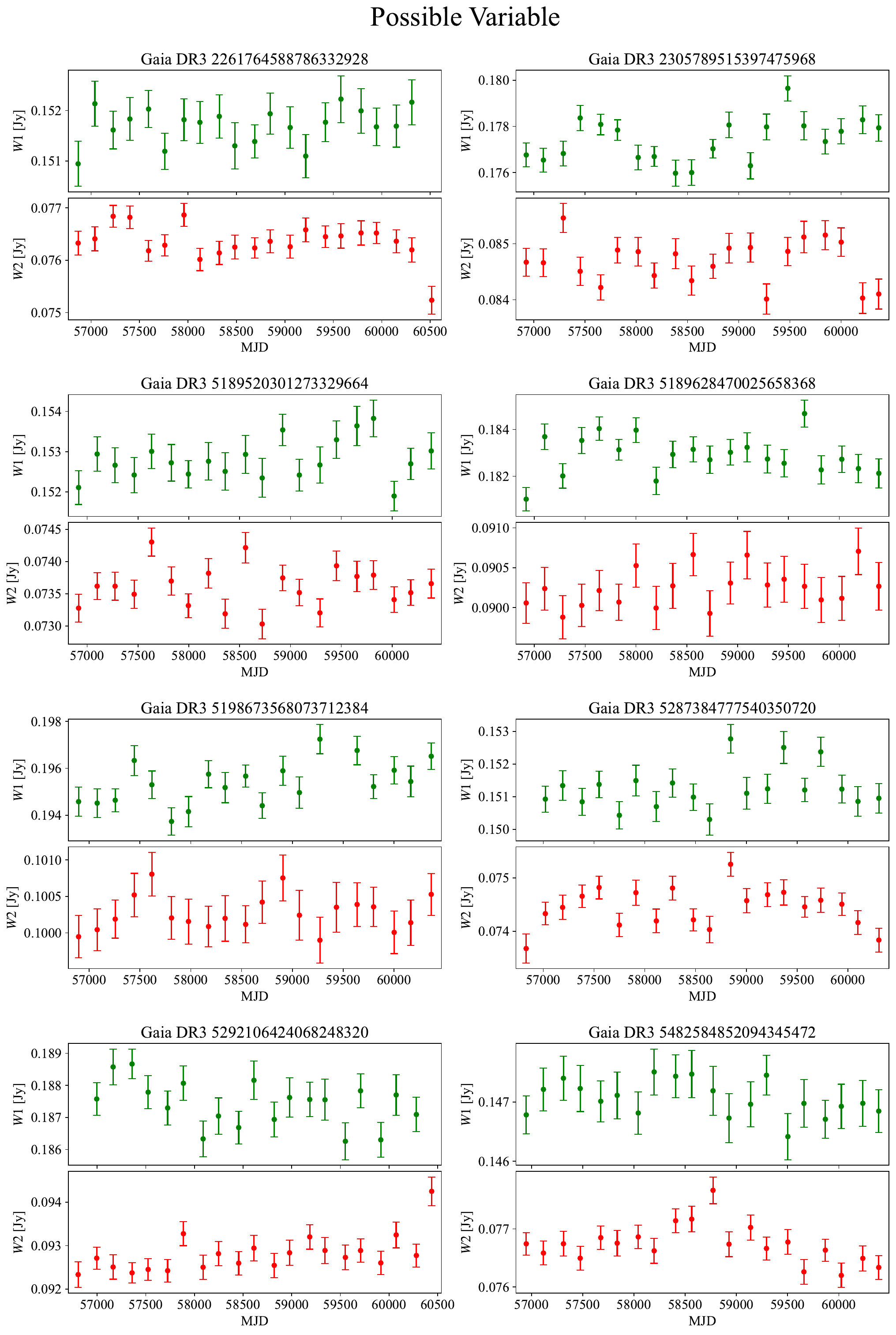}
\end{center}
\caption{(Continued)
{Alt text:
Same as the previous page, but for the remaining eight possible variables.
}
}
\end{figure*}

\clearpage

\section{Discussion}
\label{sec:discussion}
\subsection{Utility of K giants as MIR standard stars for ground-based observations}
\label{sec:Kgiants_stability}
The most important requirement for standard stars is temporal stability. The variability of K giants has been investigated primarily in the optical wavelength range. \citet{henry2000} studied day- to week-scale optical variability for 172 giant stars, including 84 K giants. They measured variability with a precision of $0.0020 \> \mathrm{mag}$ and detected variability in 43 of the 84 K giants (51\%). However, only one K giant exhibited variability greater than $0.01 \> \mathrm{mag}$, which is the precision required for standard stars in this study. In another study, \citet{ciardi2011} investigated month-scale optical variability for more than 100000 stars using data from the Kepler Space Telescope. Their sample included 7225 K giants, and from the data presented in the paper, it can be confirmed that 99\% (7144/7225) were stable to a precision of $0.01 \> \mathrm{mag}$. These previous studies indicate that, in the optical range, most K giants are stable at the $0.01 \> \mathrm{mag}$ level on timescales from days to months. In this study, it is demonstrated that K giants also exhibit high stability in the infrared and on year-scale timescales. Taken together, these results suggest that K giants are highly stable over a wide range of wavelengths and timescales, confirming their usefulness as standard stars.

Another important property for standard stars is that their spectral shape is known or predictable. Such a spectrum enables absolute photometric calibration for arbitrary observing bands and absolute spectroscopic calibration. In this regard, Cohen et al. constructed the MIR spectra of 14 bright K giants (composite spectra) by calibrating them against early-type stars and K giants whose spectra can be accurately modeled or have already been calibrated (Cohen et al. \yearcite{cohen1992a}, \yearcite{cohen1992b}, \yearcite{cohen1995}, \yearcite{cohen1996a}, \yearcite{cohen1996b}). After that, to expand the standard star network, they developed MIR spectra (template spectra) for 422 relatively bright K giants (and early M-type giant stars) by assuming that the intrinsic spectrum of each star was the same as the composite spectrum of a K giant with a similar spectral type and scaling and reddening the spectrum to match multi-wavelength observational data by adjusting the distance and interstellar extinction \citep{cohen1999}.

In the above method, it is assumed that the intrinsic MIR spectrum of a K giant is the same as that of another K giant with the same spectral type. However, \citet{sloan2015} reported variations in the depths of molecular absorption bands in the MIR among K giants even of the same spectral type. These variations can limit the accuracy of the spectrum predicted from the spectral type and consequently limit the utility of K giants as spectroscopic standard stars or photometric standard stars in the wavelength range where molecular absorption bands are present. Despite these limitations, the photometric stability of K giants confirmed in this study suggests that K giants can be used at least as photometric and spectroscopic ``reference’’ stars to examine temporal variations in photometry or spectra, although the temporal stability of their molecular absorption bands needs to be investigated.

G-type stars, particularly solar analogues, have been proposed as more suitable MIR standard stars because their spectra can be estimated more accurately than those of K giants \citep{sloan2015, rieke2023, rieke2024}. However, these stars are less numerous or fainter in the MIR than K giants. Therefore, K giants remain promising objects as standard stars for ground-based MIR observations. Further investigation of their MIR spectra or an all-sky survey providing high-quality spectra of K giants would be useful for developing a standard star network.

\subsection{Methods for removal of variable stars from sample}\label{sec:var_star_property}
Although there are few MIR variable star catalogs, optical variable stars have been widely investigated in various researches. True variable stars are expected to show variability both in the optical and in the MIR. Therefore, by referring to optical variable star catalogs and eliminating optical variable stars, MIR variable stars could be removed from the sample beforehand. Also, as described in section \ref{sec:gaiadr3}, K giants in this study were selected by imposing constraints on effective temperature and stellar radius. If MIR variability is found to be correlated with stellar parameters (e.g., temperature and luminosity), it may be possible to exclude MIR variable stars in advance by applying appropriate selection criteria to the sample. 
\par
Here, we examine possible methods for removing MIR variable stars from the sample. We start with a comparison of our K-giant samples and known optical variable star catalogs.

\subsubsection{Comparison with existing variable star catalogs}\label{sec:known_var_compare}
As explained in section \ref{sec:further_classification}, Gaia DR3 provides a flag indicating whether variability has been detected in the optical band of Gaia for each source. Among the 320 samples, variability was detected by Gaia for seven objects, all of which were classified as likely variables in this study (see also table 6). As discussed in section \ref{sec:Kgiants_stability}, optical variability examined in previous studies and MIR variability analyzed here are not necessarily identical phenomena; nevertheless, the results suggest that stars showing variability in Gaia also tend to exhibit variability in the MIR. This implies that optical variable stars should be excluded in advance when selecting MIR standard stars from large samples. In the present case, if the seven stars for which variability were detected by Gaia are removed beforehand, the fraction of non-variable stars becomes 93.0\% (291/313).
\par
\begin{figure*}[htbp]
  \begin{center}
  \includegraphics[width=1.0\linewidth]{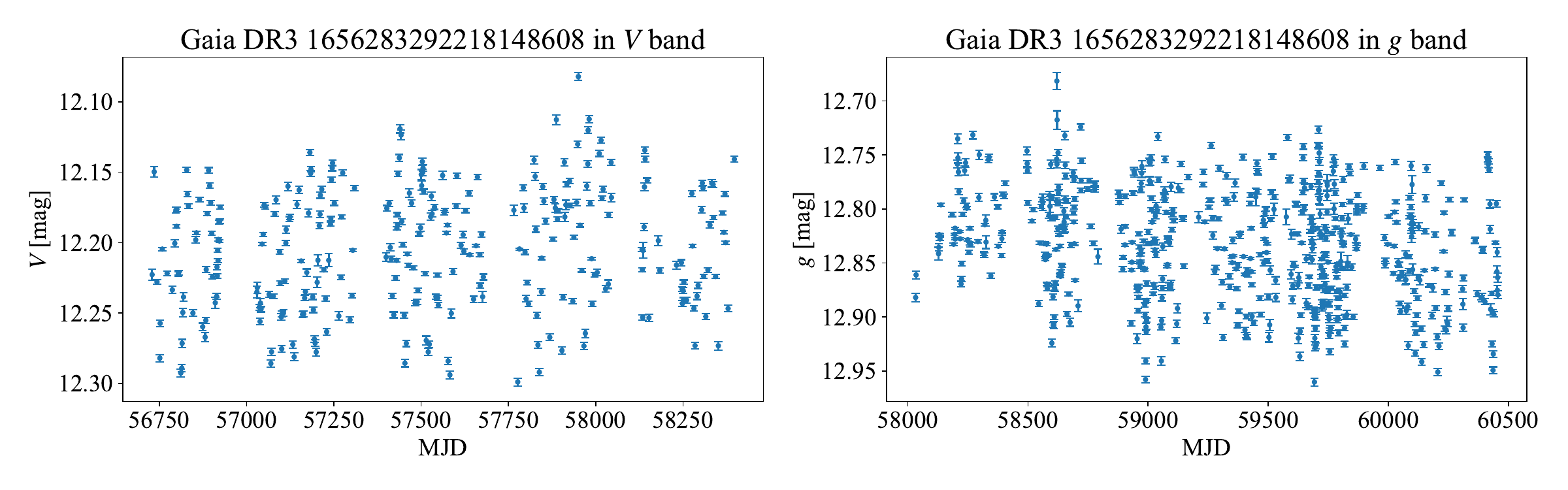}
  \end{center}
    \caption{Time-series data of ASAS-SN for Gaia DR3 1656283292218148608 (left: $V$ band; right: $g$ band).
    {Alt text: Two scatter plots. In the left panel, the x axis shows Modified Julian Date from about 56750 to 58500. The y axis shows the magnitude in the $V$ band and is inverted, with larger values toward the bottom. In the right panel, the x axis shows Modified Julian Date from about 58000 to 60500. The y axis shows the magnitude in the $g$ band and is inverted, with larger values toward the bottom.}}\label{fig:gaia_asassn}
\end{figure*}
\begin{figure*}[htbp]
  \begin{center}
  \includegraphics[width=1.0\linewidth]{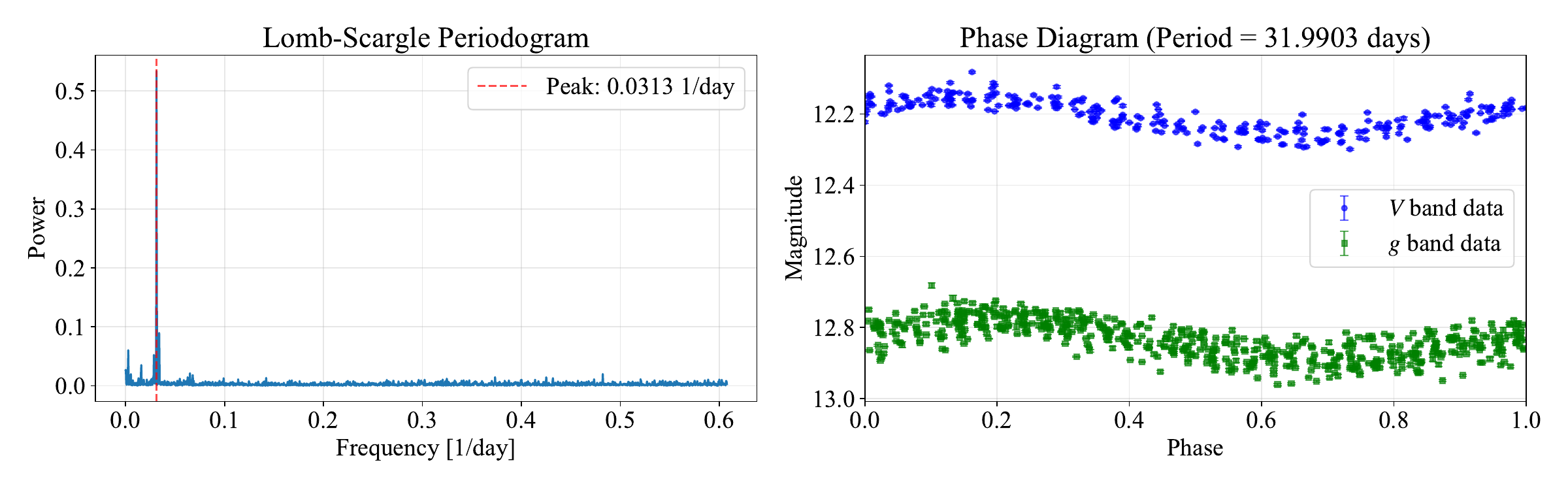}
  \end{center}
    \caption{Results of period analysis for Gaia DR3 1656283292218148608 using ASAS-SN data. The left panel shows the Lomb–Scargle periodogram, and the right panel shows the phase-folded light curve using the detected period ($\sim32$ days).
    {Alt text: Two graphs. In the left panel, the x axis shows  frequency in 1/day from 0 to about 0.6. The y axis shows the Lomb-Scargle power. It has a peak at 0.0313 1/day. In the right panel, the x axis shows phase from 0 to 1. The y axis shows the magnitude in the $V$ band or the $g$ band and is inverted, with larger values toward the bottom.}}\label{fig:gaia_asassn_ls}
\end{figure*}

We also cross-matched the 320 samples with the International Variable Star Index (VSX; \cite{watson2006}), a catalog of known variable stars, and only 12 likely variables were found to be listed in VSX. The results are summarized in table \ref{tab:probvarvsx}. The ``Type'' column indicates the variability type defined in VSX\footnote{\url{https://vsx.aavso.org/index.php?view=about.vartypes}}. As you can see, the 13 likely variables are known variable stars, with only one exception. For the remaining object, Gaia DR3 1656283292218148608, we further investigated optical variability using time-series data in the $V$ and $g$ bands of ASAS-SN. Figure \ref{fig:gaia_asassn} shows the time variation of optical brightness obtained from the ASAS-SN Sky Patrol V2.0 data (\cite{shappee2014}; \cite{hart2023}). As shown in figure \ref{fig:gaia_asassn_ls}, Lomb-Scargle periodogram analysis of these data reveals variability with a period of 32 days. These results indicate that stars classified as likely variables in this study (i.e., those showing clear variability in the MIR) also exhibit variability in the optical. Conversely, they suggest that removing stars already identified as optical variables may effectively eliminate variable stars in the MIR from the sample. For the 320 K-giant samples, if the 13 stars with detected optical variability are excluded beforehand, the fraction of non-variable stars increases to 94.8\% (291/307). Here we do not determine whether the remaining possible variables show real variability, and  assume the worst case, that is, all of them are true variable stars.

\begin{table*}[htbp]
\caption{Results of the cross-match between Gaia DR3 and the International Variable Star Index (VSX) for the 13 likely variables. 
}\label{tab:probvarvsx}
\centering
  \begin{tabular}{cccc}
  \hline
  Gaia DR3 Source ID & Gaia V flag$^*$ & Name in VSX & Type$^\dagger$ \\
  \hline 
  1656283292218148608 & G-NA &  & \\
  1712726790349542656 & G-Var & ASASSN-V J133246.00+752437.5 & VAR $^1$ \\
  1714026718034997760 & G-NA & ASASSN-V J140746.58+770858.7 & SR $^2$ \\
  1715132521790874496 & G-Var & ASASSN-V J133247.39+783739.6 & ROT $^3$ \\
  2269004151299971712 & G-NA & ASASSN-V J180926.51+751354.8 & SR \\
  2286588258509743104 & G-NA & ASASSN-V J233548.12+814450.4  & SRS $^4$ \\
  2287589260767635968 & G-Var & Gaia DR3 2287589260767635968 & RS $^5$ \\
  4663944058052504448 & G-Var & ASASSN-V J050759.09-641906.0 & SR \\
  4685297054896048640 & G-Var & ASAS J001912-7509.3 & DCEP-FU $^6$ $\vert$ ESD $^7$ \\
  5260523983352322944 & G-NA & ASAS J061445-7659.7 & E/RS $^8$ \\
  5260812776953098752 & G-Var & ASASSN-V J065257.22-760852.9 & SR \\
  5264741813038579584 & G-NA & ASASSN-V J060803.88-744130.6 & SR \\
  5483308987877527168 & G-Var & ASASSN-V J064803.72-591300.9 & SR \\
\hline
\end{tabular}
\vspace{1ex}
  \footnotesize
  \begin{flushleft}
    $^*$ G-Var = variability was detected by Gaia, G-NA = non-detection of variability. \\
    $^\dagger$ The variability type in VSX (\protect\url{https://vsx.aavso.org/index.php?view=about.vartypes}). Brief descriptions of each type are given below. \\
    $^1$ Variable star of unspecified type. Used for suspected variables lacking deeper studies. \\
    $^2$ Semi-regular variables, which are giants or supergiants of intermediate and late spectral types showing noticeable periodicity in their light changes, accompanied or sometimes interrupted by various irregularities. \\
    $^3$ Spotted stars that were not classified into a particular class. \\
    $^4$ Semi-regular pulsating red giants with short periods (several days to a month), probably high-overtone pulsators. \\
    $^5$ RS Canum Venaticorum-type binary systems. \\
    $^6$ Fundamental mode classical Cepheids. \\
    $^7$ Semi-detached eclipsing binaries. \\
    $^8$ E = Eclipsing binary systems, RS = Used as a subtype for eclipsing or ellipsoidal systems showing chromospheric activity (RS-type variability) . 
  \end{flushleft}
\end{table*}

\subsubsection{Dependence of variability on temperature and luminosity}
The two previous studies cited in section \ref{sec:Kgiants_stability} discussed the relationship between variability and effective temperature. \citet{henry2000} classified 84 K giants into three classes based on the effective temperature: early, middle, and late in order of decreasing temperature. The fractions of stars exhibiting variability larger than $0.002 \> \mathrm{mag}$ were 24\% (8/34) for early, 63\% (24/38) for middle, and 92\% (11/12) for late types, showing an increasing trend in the proportion of variable stars toward cooler stars. In addition, \citet{ciardi2011} examined the relationship between effective temperature and the standard deviation of brightness used as a variability indicator, and reported a strong negative correlation between them.
\par
The variability investigated in this study differs from that in these previous works in several respects, including wavelength, timescale, and variability amplitude used for classification. Therefore, it would not be surprising if the long-term MIR variability analyzed here did not exhibit the same temperature dependence. Nevertheless, if such dependence exists, it could help to efficiently exclude MIR-variable stars. We therefore examined the relationship between MIR variability and temperature within our K-giant samples.
\par
Based on effective temperature $T_\mathrm{eff}$, the samples were divided into late ($3700 \> < \> T_\mathrm{eff} \> \le \> 4200 \> \mathrm{K})$, middle ($4200 \> < \> T_\mathrm{eff} \> \le \> 4700 \> \mathrm{K})$, and early ($4700 \> < \> T_\mathrm{eff} \> \le \> 5200 \> \mathrm{K})$ classes. The fractions of variable stars, which are composed of likely variable and possible variable, were 7.3\% (14/191) for early, 9.8\% (12/123) for middle, and 50\% (3/6) for late. When only likely variables were considered as variable stars, the fractions became 3.7\% (7/191), 4.0\% (5/123), and 17\% (1/6), respectively. In both cases, no clear trend such as that reported by \citet{henry2000} was confirmed. These results indicate that the MIR variability examined in this study does not show a strong dependence on temperature and that temperature information is not very useful for excluding variable stars.
\par
\begin{figure*}[htbp]
  \begin{center}
  \includegraphics[width=1.0\linewidth]{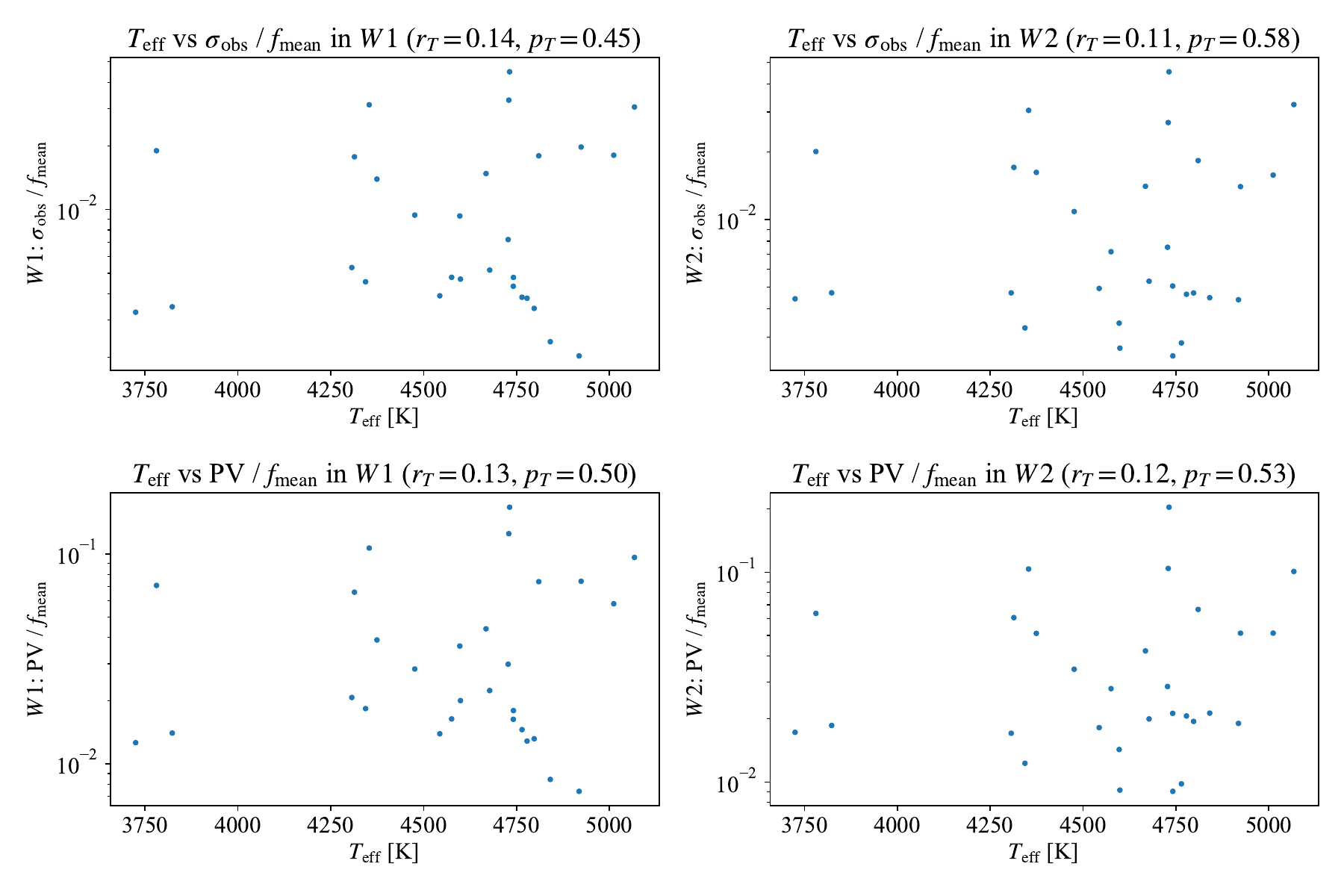}
  \end{center}
    \caption{Scatter plots of $T_\mathrm{eff}$ versus $\sigma_\mathrm{obs}/f_\mathrm{mean}$ in the $W1$ and $W2$ (top), and of $T_\mathrm{eff}$ versus $\mathrm{PV}/f_\mathrm{mean}$ in the $W1$ and $W2$ (bottom) for the 29 K giants classified as variable. For each case, the correlation coefficient ($r_T$) and its corresponding p-value ($p_T$) are written next to the title.
    {Alt text: 
    Four scatter plots. Top-left and top-right panels show the correlations between the ratio of the standard deviation of epoch-averaged fluxes to their mean and the stellar effective temperature for $W1$ and $W2$, respectively. X axis shows effective temperature from 3700 to 5200 Kelvin, and y axis shows the ratio on a logarithmic scale from 0.002 to 0.05. Bottom panels are similar, but for the ratio of the peak-to-valley of epoch-averaged fluxes to their mean and the effective temperature. Y axis shows the ratio on a logarithmic scale from about 0.006 to 0.2.
    }
    }\label{fig:teff_vs_sigobs_pv}
\end{figure*}

We also examined whether correlations exist between effective temperature $T_\mathrm{eff}$ and the variability indicators used in this study, $\sigma_\mathrm{obs}/f_\mathrm{mean}$ and $\mathrm{PV}/f_\mathrm{mean}$. Because the measured brightness of non-variable stars is expected to fluctuate due to observational uncertainties and thus be independent of temperature, this analysis was restricted to variable stars only. The purpose here is therefore to understand the properties of variable stars rather than to exclude them.
Figure \ref{fig:teff_vs_sigobs_pv} shows four scatter plots for the 29 K giants classified as variable, with effective temperature on the horizontal axis and $\sigma_\mathrm{obs}/f_\mathrm{mean}$ or $\mathrm{PV}/f_\mathrm{mean}$ in each band on the vertical axis. The correlation coefficients $r_T$ and the corresponding p-values $p_T$ are $r_T = 0.14, p_T=0.45$ ($W1$) and $r_T = 0.11, p_T=0.58$ ($W2$) for $\sigma_\mathrm{obs}/f_\mathrm{mean}$, and $r_T = 0.13, p_T=0.50$ ($W1$) and $r_T = 0.12, p_T=0.53$ ($W2$) for $\mathrm{PV}/f_\mathrm{mean}$. In all cases, only weak or statistically insignificant positive correlations were found, and the strong negative correlation reported by \citet{ciardi2011} was not found. Consequently, no firm conclusion about the relationship between temperature and variability could be drawn.

\par
\begin{figure*}[htbp]
\begin{center}
\includegraphics[width=1.0\linewidth]{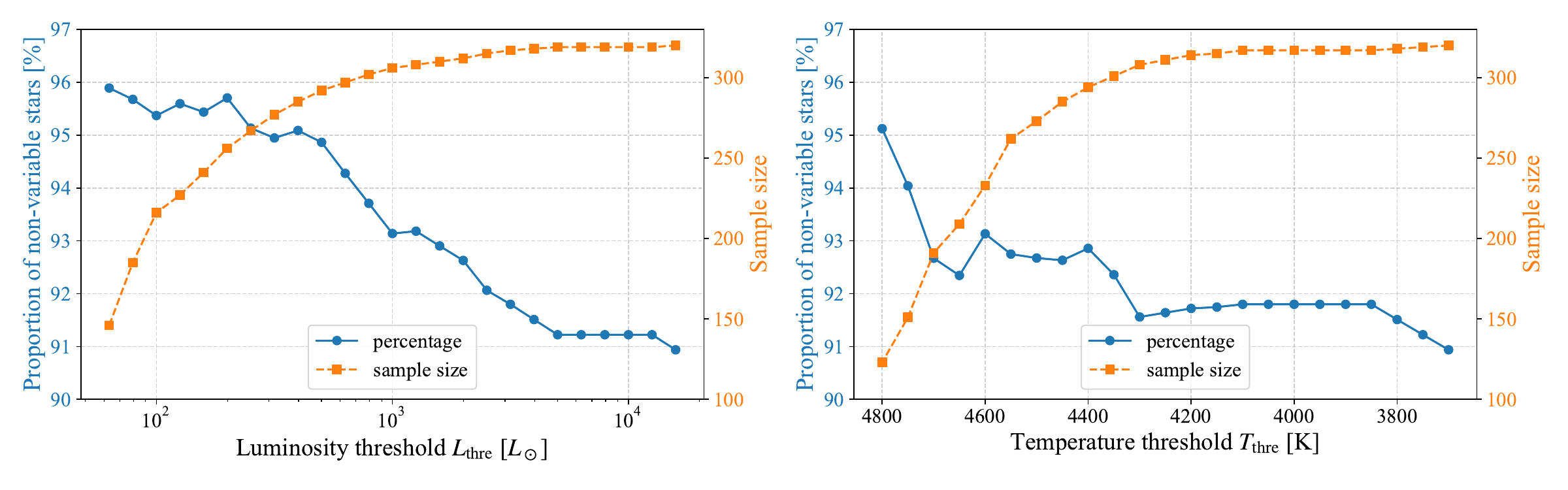}
\end{center}
\caption{The left figure shows the change in the number of stars with $L$ values smaller than a given threshold $L_\mathrm{thre}$ (orange) and the proportion of non-variable stars among them (blue). $L_\mathrm{thre}$ ranges from $10^{1.8} \, L_\odot$ to $10^{4.2} \, L_\odot$ in 0.1-exponent increments. Similarly, the right figure shows the change in the number of stars with $T_\mathrm{eff}$ values greater than a given threshold $T_\mathrm{thre}$ (orange) and the proportion of non-variable stars among them (blue). $T_\mathrm{thre}$ ranges from $3700 \> \mathrm{K}$ to $4800 \> \mathrm{K}$ in $50 \> \mathrm{K}$ increments. The minimum value for $L_\mathrm{thre}$ and the maximum value for $T_\mathrm{thre}$, namely $10^{1.8} \, L_\odot$ and $4800 \> \mathrm{K}$, were set to ensure the sample size of stars was not too small, specifically to be at least 100 stars in each case.
{Alt text:
Two line graphs, each showing two types of data overlaid with dual y axes. In the left panel, the x axis shows luminosity on a logarithmic scale from 50 to 20000 solar luminosity. The left y axis shows the percentage of non-variable stars, and the right y axis shows the sample size. In the right panel, the x axis shows the effective temperature from 3700 to 4800 Kelvin and is plotted in decreasing order from left to right. The left y axis shows the percentage of non-variable stars, while the right y axis shows the sample size.
}}\label{fig:ppn_nv_l_teff}
\end{figure*}

Instead, we discovered another potential trend in them: more luminous stars may tend to be variable. The left panel in figure \ref{fig:ppn_nv_l_teff} shows the change in the proportion of non-variable stars among stars with luminosities ($L$) smaller than a given threshold, and the right panel shows the change in the proportion of non-variable stars among stars with $T_\mathrm{eff}$ values greater than a given threshold. Looking at these figures, it appears that while there is some tendency for the proportion of variable stars to depend on the effective temperature, there does seem to be a clear tendency for it to depend on the luminosity. In particular, the fraction of non-variable stars clearly decreases once the luminosity exceeds approximately $200 \, L_\odot$. This result suggests that luminosity is a useful parameter for removing variable stars.

\subsubsection{Strategy for selecting MIR standard stars by limiting samples}\label{sec:select_strategy}
Based on the discussion above, an effective strategy for selecting MIR standard stars from K-giant samples can be summarized as follows.
\par
First, an upper limit on luminosity is imposed, taking into account the dependence of the fraction of variable stars on luminosity. From figure \ref{fig:ppn_nv_l_teff}, a value of 
$200 \, L_\odot$ is adopted as it retains a large sample size while maintaining a high fraction of non-variable stars. With this limit, the fraction of non-variable stars in the present K-giant samples becomes 95.7\% (245/256). Next, stars with confirmed optical variability are excluded from the samples based on the variability flag in Gaia DR3, cross-matching with catalogs of known variable stars and analyses of existing observational data. In the present samples, four stars satisfy both $L \le 200 \, L_\odot$ and confirmed optical variability. By removing these objects, the probability of selecting MIR standard stars increases to 97.2\% (245/252). Table \ref{tab:nvKg_proportion} summarizes how the number and fraction of non-variable stars in the K-giant samples change as these selection criteria and procedures are applied.

\begin{table*}[htbp]
  \caption{Changes in the number and fraction of non-variable K giants when various corrections and selection criteria are applied to the present sample.}
  \label{tab:nvKg_proportion}
  \centering
  
  \renewcommand{\tabularxcolumn}[1]{m{#1}}

  \begin{tabularx}{\textwidth}{X c c c} 
    \toprule
    Processing / Selection Criteria & Total Sample Size & Number of Non-variable Stars & Fraction of Non-variable Stars \\
    \midrule
    None & 320 & 234 & 73.1\% \\
    \midrule
    Accounting for the uncertainty in the zero-point offset correction & 320 & 291 & 90.9\% \\
    \midrule
    Accounting for the uncertainty in the zero-point offset correction \newline
    + Excluding stars with variability flags in Gaia & 313 & 291 & 93.0\% \\
    \midrule
    Accounting for the uncertainty in the zero-point offset correction \newline
    + Excluding known optical variable stars & 307 & 291 & 94.8\% \\
    \midrule
    Accounting for the uncertainty in the zero-point offset correction \newline
    + Limiting luminosity to $L \le 200\,L_\odot$ & 256 & 245 & 95.7\% \\
    \midrule
    Accounting for the uncertainty in the zero-point offset correction \newline
    + Excluding known optical variable stars \newline
    + Limiting luminosity to $L \le 200\,L_\odot$ & 252 & 245 & 97.2\% \\
    \bottomrule
  \end{tabularx}
\end{table*}

\subsection{Simultaneous observations using K giants as MIR standard stars
}
As noted in section \ref{sec:intro}, simultaneous observation of a science target and a standard star is highly effective for achieving high-precision photometry in the MIR. For that purpose, observing a target and a standard star in the same FoV is desirable but challenging. As a mechanism to achieve it, the mid-infrared instrument for the TAO 6.5-m telescope, MIMIZUKU \citep{miyata2010}, is equipped with a unique optical device called ``Field Stacker (FS)''.
It enables us to simultaneously observe two fields separated by less than 25 arcminutes \citep{uchiyama2016}. In this section, we examine how much area we can simultaneously observe a target star and K giants, which are candidates for MIR standard stars, using a device like FS with telescopes of several sizes. 
\par 
We consider imaging observations in the $N$ band with 6.5\,m, 8\,m, and 30\,m telescopes. Here, we take TAO/MIMIZUKU, Subaru/COMICS (\cite{kataza2000}; \cite{okamoto2003}) and TMT/MICHI (\cite{packham2018}) as MIR instruments of 6.5\,m, 8\,m, and 30\,m telescopes, respectively. MIMIZUKU is equipped with a filter named $N11.5$, which has a center wavelength ($\lambda_c$) of $11.5 \> \mathrm{\mu m}$ and a bandwidth ($\Delta\lambda$) of $1.02 \> \mathrm{\mu m}$.
When using this filter, the expected sensitivity at 1 sigma for 1 second and the saturation limit are approximately $0.06 \> \mathrm{Jy}$ and $210 \> \mathrm{Jy}$. Using these values as criteria, standard stars should be brighter than $6.7 \> \mathrm{mag}$ and fainter than $-2.2 \> \mathrm{mag}$ in the WISE $W3$ band (effective wavelength = $12.1 \> \mathrm{\mu m}$). In the Gaia data, 84654 K giants meet the criteria.
As the sensitivity in the case of COMICS, we adopted $25 \> \mathrm{mJy}$, the sensitivity at 1 sigma for 1 second of $N11.7$ filter ($\lambda_c =11.7 \> \mathrm{\mu m}$, $\Delta\lambda = 1.0 \> \mathrm{\mu m}$)\footnote{\url{https://subarutelescope.org/Archive/Instruments/COMICS/camera/sensitivity.html}}. Regarding the case of TMT/MICHI, we estimated the sensitivity by scaling that of Subaru/COMICS with the inverse square of the telescope diameter. 
Based on the sensitivity values, standard stars should be brighter than $7.6 \> \mathrm{mag}$ for COMICS and $10.5 \> \mathrm{mag}$ for MICHI in the $W3$. Because we have no information about saturation limits for COMICS and MICHI, only sensitivities were used as criteria for standard stars. In the Gaia data, 229600 K giants meet the criteria for COMICS and 2411748 K giants for MICHI. 
\par
\begin{figure*}[htbp]
\begin{center}
\includegraphics[width=1.0\linewidth]{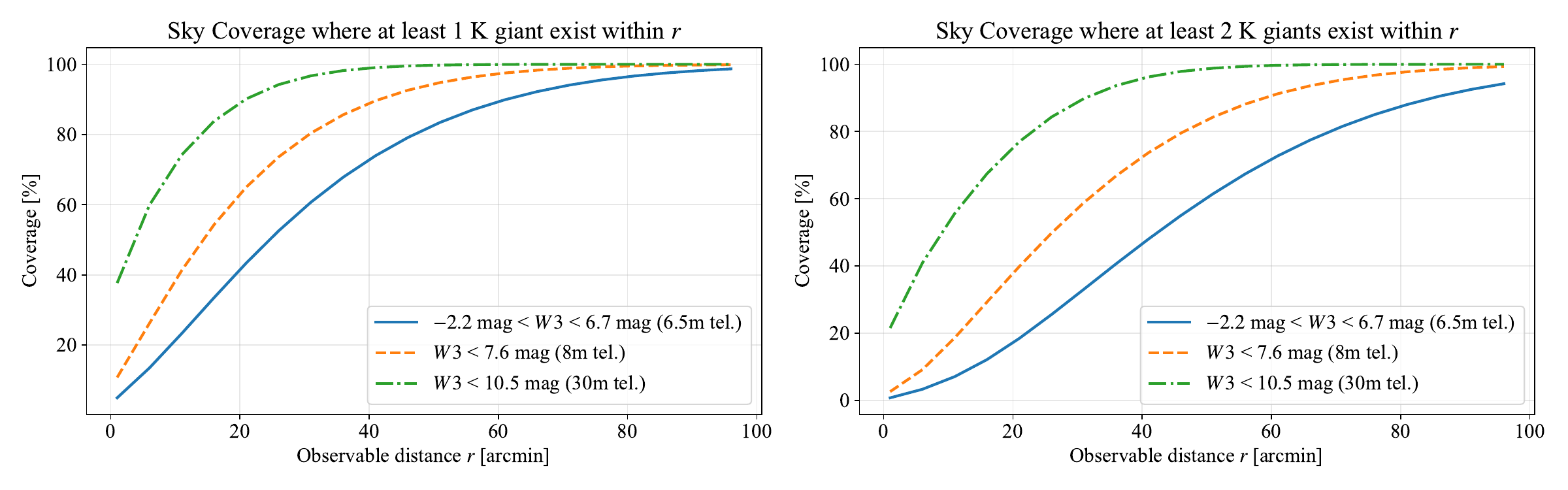}
\end{center}
\caption{Plots that show the change of the ratio of the sky coverage where 1 or more K giants are present (left) and 2 or more K giants are present (right) within the simultaneously observable distance $r$ to the entire sky. The blue solid line, the orange dashed line, and the green dash-dotted line represent the cases that use bright enough K giants for observations in the $N$ band of 6.5\,m, 8\,m, and 30\,m telescopes, respectively.
{Alt text: Two line graphs. In both panels, the x axis shows the simultaneously observable distance $r$ in arcminute from 1 to 100. The y axis shows the sky coverage in percent from 0 to 100.}}\label{fig:coverage_12Kg}
\end{figure*}

Using these K giants, we searched for regions containing at least one K giant within a radius $r$, varying $r$ from 1 to 100 arcminutes. The left panel of figure \ref{fig:coverage_12Kg} shows how the area of the regions changes with respect to $r$ in the cases of 6.5\,m, 8\,m, and 30\,m telescopes. Here, $r$ corresponds to the simultaneously observable distance of an FS-like device. In such regions, it is expected that we can observe a target and an MIR standard star simultaneously with a probability of at least 90.9\% based on the result obtained in section \ref{sec:results}. At $r=$ 1 arcminute, a separation potentially observable even without an FS-like device, such observations are possible in $5\%$, $11\%$, and $38\%$ of the entire sky with 6.5\,m, 8\,m, and 30\,m telescopes, respectively. This increase in covered areas is due to fainter K giants being detectable with larger apertures. In the case of MIMIZUKU with an FS-device, using a 6.5\,m telescope with $r=$ 25 arcminutes, observations with at least one K giant can be conducted in $51\%$ of the entire sky.
To cover the entire sky, $r \sim40$ arcminutes with 30\,m telescopes is necessary. However, such observations would be difficult to realize, given that the FoV of 30-m class telescopes is expected to be around 15 arcminutes, as in the case of TMT \citep{nelson2008}. 
Equipping 30\,m telescopes with an FS-like device covering $r = 15$ arcminutes makes it possible to observe $82\%$ of the entire sky.
\par
In regions where only one K giant exists within the simultaneously observable distance, it is expected that an MIR standard star can be selected with a probability of 90.9\%; however, this also implies a 9.1\% chance of selecting a variable star. To eliminate this risk, one can prepare multiple K giants for a single target. As an example, consider a case in which two K giants (A and B) exist within the simultaneously observable distance from the target, and one wishes to determine observationally whether the target is variable. First, the target and A are observed as a pair with an FS-like device. If variability is detected, the target is then observed with B as a new pair. If the same variability is seen with both A and B, it is extremely unlikely that A and B vary synchronously, so the target can be concluded to be variable. If variability disappears when paired with B, then B and the target are not varying synchronously, implying that A is variable while the target is not. If variability is observed with both pairs but with different behaviors, both A and B may themselves be variable, and the variability of the target cannot be determined. The probability of this situation is low, $(1-0.909)^2 =0.83\%$. Even in this case, a non-variable target would not be misidentified as variable. Conversely, if variability is detected using two or more K giants with an FS-like device, the result can be regarded as reliable.
\par
The right plot of figure \ref{fig:coverage_12Kg} shows how the sky containing two or more K giants within the simultaneously observable distance ($r$) changes with respect to $r$ in the 3 cases. Considering the case of $r=$ 1 arcminute, accurate MIR observations are possible in $0.8\%$, $3\%$, and $22\%$ of the entire sky with 6.5\,m, 8\,m, and 30\,m telescopes, respectively. In the case of MIMIZUKU with an FS-device, we can see that accurate MIR observations are possible in $24\%$ of the entire sky. 
Assuming 30\,m telescopes with $r=$ 15 arcminutes, 65\% of the entire sky can be covered. In each case described here, though the accurately observable area shows a decrease compared to the area which contains at least one K giant within $r$, there still remains a certain amount of observable area.
\par
When using all of the 436 standard stars defined by Cohen et al. without any magnitude limitation, we can simultaneously observe a target and a standard star in 0.8\% of the entire sky with $r=$ 25 arcminutes, and in 0.4\% of the entire sky with $r=$ 15 arcminutes. Instead, using K giants as MIR standard stars enables accurate observations in $24\%$ and $65\%$ of the entire sky in the cases of MIMIZUKU and TMT, as described above. This shows that using K giants is a highly effective strategy for conducting simultaneous observations with standard stars.

\section{Conclusion}
In this paper, we investigated the photometric stability of K giants to examine their suitability as MIR standard stars for ground-based observations, because they have favorable properties for this purpose: they are intrinsically bright in the MIR, numerous, and widely distributed across the sky.

We examined the brightness variations at the level of $0.01 \> \mathrm{mag}$ by selecting K giants from Gaia DR3 and extracting accurate time-series MIR data in the $W1$ and $W2$ bands from the NEOWISE Final Data Release. Because NEOWISE data contain uncorrected variations in calibration stability, we applied corrections to accurately assess MIR variability. In order to evaluate MIR variability, we computed the standard deviation, the peak-to-valley ratio and the accuracy limit due to measurement uncertainties in each of the $W1$ and $W2$ bands for every K giant. As a result, $90.9\% \, (291/320)$ of K giants are photometrically stable enough to serve as MIR standard stars. The remaining K giants were identified as variable, and we divided them into `likely variable’ and `possible variable’ based on their standard deviations and correlation coefficients in $W1$ and $W2$. Of the 29 variable K giants, 13 were classified as likely variables and 16 as possible variables.

Checking an existing variable star catalog and optical observational data, we found that all of the 13 likely variables were exhibiting variability also in the optical. This suggests that removing optical variable stars leads to effective elimination of MIR variable stars from the sample.

We calculated the fractions of MIR variable stars in the 320 K giants for the late, middle, and early classes to examine the trend of the percentage of variable stars among spectral subclasses reported in previous studies. Also, a simpler trend of standard deviation correlating with temperature in another study was investigated. These trends were not confirmed and we regarded that this result is due to the difference in timescales and/or orders of variation. Instead, we identified a possible alternative trend: stellar variability appears to depend on luminosity, with more luminous stars being more likely to vary. By combining known variability information in the optical with the luminosity trend, the probability of selecting MIR standard stars from a large sample of K giants can be increased to 97.2\%.

Because the MIR spectra of K giants are difficult to predict accurately within molecular absorption bands, there are limitations in using them as standard stars at these wavelengths. However, the results of this study strongly indicate that K giants are temporally stable and usable at least as reference stars for examining relative photometric or spectroscopic variations over time.

We evaluated the usefulness of K giants as MIR standard stars by taking Field Stacker, a device for a new MIR instrument MIMIZUKU as an example. 
For $N$ band observations with TAO/MIMIZUKU, the area where we can find two or more K giants that are simultaneously observable with a target is $24\%$ of the entire sky. 
In such an area, it is expected that we can detect the variability of a target accurately. We also calculated the area for MIR instruments of other size telescopes, namely, Subaru/COMICS and TMT/MICHI. 

\section*{Supplementary data} 
The following supplementary data is available at PASJ online: E-table 1 (complete listing of table 4).

\begin{ack}
We thank the anonymous referee for the constructive comments and suggestions.

This work has made use of data from the European Space Agency (ESA) mission {\it Gaia} (\url{https://www.cosmos.esa.int/gaia}), processed by the {\it Gaia} Data Processing and Analysis Consortium (DPAC, \url{https://www.cosmos.esa.int/web/gaia/dpac/consortium}). Funding for the DPAC has been provided by national institutions, in particular the institutions participating in the {\it Gaia} Multilateral Agreement. 

This publication makes use of data products from the Near-Earth Object Wide-field Infrared Survey Explorer (NEOWISE), which is a joint project of the Jet Propulsion Laboratory/California Institute of Technology and the University of California, Los Angeles. NEOWISE is funded by the National Aeronautics and Space Administration.

{T.K.} acknowledges the support by JSPS KAKENHI Grant Numbers JP26K00739 and JP24H00271. {T.M.} acknowledges the support by JSPS KAKENHI Grant Number JP26K00738. 

The authors used ChatGPT for translation and polishing the manuscript.
\end{ack}

\section*{Data availability} 
 The data underlying this article are available in Gaia ESA Archive, Infrared Science Archive (IRSA), VizieR, and ASAS-SN Sky Patrol Photometry Database, at https://gea.esac.esa.int/archive/, https://irsa.ipac.caltech.edu/frontpage/, http://vizier.cds.unistra.fr/viz-bin/VizieR, and http://asas-sn.ifa.hawaii.edu/skypatrol/, respectively.


\begin{thebibliography}{}
\bibitem[Ciardi et al.(2011)]{ciardi2011}
  Ciardi, D. R., et al. 2011, AJ, 141, 108
\bibitem[Cohen et al.(1992a)]{cohen1992a}
  Cohen, M., Walker, R. G., Barlow, M. J., \& Deacon, J. R. 1992a, AJ, 104, 1650
\bibitem[Cohen et al.(1999)]{cohen1999}
  Cohen, M., Walker, R. G., Carter, B., Hammersley, P., Kidger, M., \& Noguchi, K. 1999, AJ, 117, 1864
\bibitem[Cohen et al.(1992b)]{cohen1992b}
  Cohen, M., Walker, R. G., \& Witteborn, F. C. 1992b, AJ, 104, 2030
\bibitem[Cohen et al.(1996a)]{cohen1996a}
  Cohen, M., Witteborn, F. C., Bregman, J. D., Wooden, D. H., Salama, A., \& Metcalfe, L. 1996a, AJ, 112, 241 
\bibitem[Cohen et al.(1996b)]{cohen1996b}
  Cohen, M., Witteborn, F. C., Carbon, D. F., Davies, J. K., Wooden, D. H., \& Bregman, J. D. 1996b, AJ, 112, 2274 
\bibitem[Cohen et al.(1995)]{cohen1995}
  Cohen, M., Witteborn, F. C., Walker, R. G., Bregman, J. D., \& Wooden, D. H. 1995, AJ, 110, 275
\bibitem[Cutri et al.(2021)]{cutri2021}
  Cutri, R. M., et al. 2021, VizieR Online Data Catalog, II/328
\bibitem[Fekel \& Henry(1998)]{fekel1998}
  Fekel, F. C., \& Henry, G. W. 1998, in ASP Conf. Ser. 154, Cool Stars, Stellar Systems, and the Sun, ed. R. A. Donahue \& J. A. Bookbinder (San Francisco : ASP), 755
\bibitem[Gaia Collaboration et al.(2016)]{gaia2016}
  Gaia Collaboration, et al. 2016, A\&A, 595, A1
\bibitem[Gaia Collaboration et al.(2023)]{gaia2023}
  Gaia Collaboration, et al. 2023, A\&A, 674, A1
\bibitem[Ginsburg et al.(2019)]{ginsburg2019} 
  Ginsburg, A., et al. 2019, AJ, 157, 98
\bibitem[Hart et al.(2023)]{hart2023}
  Hart, K., et al. 2023, arXiv:2304.03791
\bibitem[Henry et al.(2000)]{henry2000}
  Henry, G. W., Fekel, F. C., Henry, S. M., \& Hall, D. S. 2000, ApJS, 130, 201
\bibitem[Hoffleit \& Jaschek(1982)]{hoffleit1982}
  Hoffleit, D., \& Jaschek, C. 1982, The Bright Star Catalog, 4th ed. (New Haven, Yale University Observatory)
\bibitem[Jorissen et al.(1997)]{jorissen1997}
  Jorissen, A., Mowlavi, N., Sterken, C., \& Manfroid, J. 1997,
  A\&A, 324, 578
\bibitem[Kataza et al.(2000)]{kataza2000}
  Kataza, H., Okamoto, Y., Takubo, S., Onaka, T., Sako, S., Nakamura, K., Miyata, T., \& Yamashita, T. 2000, in Proc. SPIE, 4008, Optical and IR Telescope Instrumentation and Detectors, ed. M. Iye \& A. F. M. Moorwood (Bellingham, WA: SPIE), 1144
\bibitem[Mainzer et al.(2011)]{mainzer2011}
  Mainzer, A., et al. 2011, ApJ, 731, 53
\bibitem[Mainzer et al.(2014)]{mainzer2014}
  Mainzer, A., et al. 2014, ApJ, 792, 30
\bibitem[Miyata et al.(2010)]{miyata2010}
  Miyata, T., et al. 2010, Proc. SPIE, 7735, 77353P
\bibitem[Nelson \& Sanders(2008)]{nelson2008}
  Nelson, J., \& Sanders, G. H. 2008, Proc. SPIE, 7012, 70121A
\bibitem[Okamoto et al.(2003)]{okamoto2003}
  Okamoto, Y. K., Kataza, H., Yamashita, T., Miyata, T., Sako, S., Takubo, S., Honda, M., \& Onaka, T. 2003, in Proc. SPIE 4841, Instrument Design and Performance for Optical/Infrared Ground-based Telescopes, ed. M. Iye \& A. F. M. Moorwood (Bellingham, WA: SPIE), 169
\bibitem[Packham et al.(2018)]{packham2018}
  Packham, C., et al. 2018, Proc. SPIE, 10702, 10702A0
\bibitem[Percy(1993)]{percy1993}
  Percy, J. R. 1993, PASP, 105, 1422
\bibitem[Querel et al.(2014)]{querel2014}
  Querel, R. R., \& Kerber, F. 2014, Proc. SPIE, 9147, 914792 
\bibitem[Rieke et al.(2023)]{rieke2023}
  Rieke, G. H., Engelke, C., Su K., \& Casagrande, L. 2023, AJ, 165, 99
\bibitem[Rieke et al.(2024)]{rieke2024}
  Rieke, G. H., Schlawin, E., Proffitt, C. R., \& Willmer, C. 2024, AJ, 167, 213
\bibitem[Shappee et al.(2014)]{shappee2014}
  Shappee, B. J., et al. 2014, ApJ, 788, 48 
\bibitem[Sloan et al.(2015)]{sloan2015}
  Sloan, G. C., Herter, T. L., Charmandaris, V., Sheth, K., Burgdorf, M., \& Houck, J. R. 2015, AJ, 149, 11
\bibitem[Uchiyama et al.(2016)]{uchiyama2016}
  Uchiyama, M. S., et al. 2016, Proc. SPIE, 9912, 99125N
\bibitem[Watson et al.(2006)]{watson2006}
  Watson, C. L., Henden, A. A., \& Price, A. 2006, in Proc. 25th Annual Conf. of the Society for Astronomical Sciences, ed. B. D. Warner et al.(Rancho Cucamonga: Society For Astronomical Science), 47
\end{thebibliography}

\end{document}